\pdfoutput=1
\documentclass[11pt]{article}

\usepackage{jheppub}
\usepackage{amsmath}
\usepackage{verbatim}
\usepackage{amssymb}
\usepackage{inputenc, array}
\usepackage{textcomp}
\usepackage{bm}
\usepackage{physics}
\usepackage{simpler-wick}
\usepackage{appendix}
\usepackage{xcolor}
\usepackage{comment}
\usepackage{cleveref}
\usepackage{float}
\usepackage{physics}
\usepackage{slashed}
\usepackage{amsfonts,dsfont}
\usepackage{mathrsfs}
\usepackage{mathtools}
\usepackage{bbm}
\usepackage{graphicx}
\usepackage{standalone}
\usepackage{pgfplots}
\pgfplotsset{compat=1.18}
\usepackage{tikz}
\usetikzlibrary{shapes}

\newcommand{\be}[1]{\begin{equation}\label{#1} }
\newcommand{\ee}{\end{equation}}
\newcommand{\bes}[1]{\begin{subequations}\label{#1} }
\newcommand{\ees}{\end{subequations}}
\newcommand{\bea}[1]{\begin{eqnarray}\label{#1} }
\newcommand{\eea}{\end{eqnarray}}

\newcommand{\ga}{\gamma}

\newcommand{\s}{\sigma}

\renewcommand{\dd}{\mathrm{d}}

\newcommand{\vvv}{v}
\newcommand{\nnn}{n}
\newcommand{\hhh}{h}
\newcommand{\www}{w}

\newcommand{\sqrtgamma }{\sqrt{\gamma}}

\newcommand{\HHH}{H}
\newcommand{\NNN}{N}
\newcommand{\GA}{\Gamma}

\newcommand{\Ta}{T_1}
\newcommand{\Tb}{T_2}
\newcommand{\hatTa}{\widetilde{T}_1}
\newcommand{\hatTb}{\widetilde{T}_2}

\newcommand{\LA}{\lambda}

\newcommand{\PS}{\psi}

\newcommand{\NN}{\mathcal{N}}
\newcommand{\HH}{\mathcal{H}}

\newcommand\dotderiv[1]{\dot{#1}}
\newcommand\primederiv[1]{{#1}^\prime}

\newcommand\ddotderiv[1]{\ddot{#1}}
\newcommand\pprimederiv[1]{{#1}^{\prime\prime}}

\newcommand{\RRR}{\mathcal{R}}
\newcommand{\BBB}{\mathcal{B}}

\newcommand{\vart}{t}
\newcommand{\vary}{y}

\newcommand{\varx}{x}

\newcommand{\varTilt}{\Tilde{t}}
\newcommand{\varTily}{\widetilde{y}}

\newcommand{\varTilx}{\widetilde{x}}

\newcommand{\alp}{\alpha}
\newcommand{\bet}{\beta}

\newcommand{\jac}{g}
\newcommand{\jjj}{j}

\newcommand\dotprimederiv[1]{\dot{#1}^\prime}

\newcommand{\mytitle}{Carroll anomalies in two dimensions}

\title{\mytitle}

\author[a]{Daniel Grumiller,}  
\author[a,b]{Lucas de Souza,}
\author[b]{Dmitri Vassilevich}
\affiliation[a]{Institute for Theoretical Physics, TU Wien, Wiedner Hauptstr.~8-10, A-1040 Vienna, Austria} 

\affiliation[b]{CMCC-Universidade Federal do ABC,\\ Avenida dos Estados 5001, CEP 09210-580, Santo Andr\'e, S.P. Brazil}

\preprint{TUW-26-08}

\emailAdd{grumil@hep.itp.tuwien.ac.at}
\emailAdd{lucas.souza4799@gmail.com}
\emailAdd{dvassil@gmail.com}

\abstract{We study two-dimensional Carrollian conformal field theories with an arbitrary anisotropy exponent $z$ of Weyl rescalings. Solving the Wess--Zumino consistency conditions, we find all Weyl and boost anomalies up to mass dimension two. Their form and number depend on $z$: a mixed Weyl-boost anomaly exists for all $z$, while additional anomalies arise for $z=1,0,-1$. We integrate the anomalies to anomalous actions, derive the anomalous Ward identities, and match each anomaly coefficient with a central charge of the corresponding conformal Carroll algebra, i.e., BMS$_3$, twisted warped Virasoro, BMS$_2$, or its generic-$z$ counterpart. The only central charge without an anomaly counterpart (for BMS$_2$) arises from a zero mode of the energy-momentum tensor when space is compact. As a byproduct, we obtain the finite transformation law (generalized Schwarzian) for generic $z$. For $z=0$, we find a mixed anomaly not considered previously.}

\begin{document}
\maketitle
\renewcommand{\thefootnote}{\arabic{footnote}}
\setcounter{footnote}{0}


\section{Introduction}\label{sec:intro}

Quantum anomalies describe the breaking of classical symmetries due to quantization. In this paper we study them for Carrollian theories in two dimensions (2D), motivated by flat space holography, on which we elaborate further below.

Anomalies are local, depend on just a few universal structures, and are typically one-loop exact. In lower dimensions, anomalies allow an almost complete reconstruction of the partition function. This makes them a powerful tool for studying quantum field theories. 

To illustrate this point, consider the well-known Weyl anomaly of Lorentzian theories in 2D. The scale anomaly (response of the one-loop effective action to local rescalings with a parameter $\lambda$) is proportional to $\int\dd^2x\sqrt{|g|}\,\lambda\,R$. This anomaly can be integrated to a nonlocal Polyakov \cite{Polyakov:1981rd} action  $\propto\int\dd^2x\,R\,\Box^{-1}\,R$. Using this action, one can relate the proportionality coefficient to the associated CFT central charge. Note that the Weyl anomaly in 2D allows one to compute the energy-momentum tensor up to two state-dependent integration functions and, in particular, to calculate the Hawking flux \cite{Christensen:1977jc}.

There are many methods for calculating quantum anomalies. We use an algebraic approach based on the Wess--Zumino (WZ) consistency conditions \cite{Wess:1971yu,Bonora:1985cq,Barnich:2000zw}. We look for the anomalies in the form of local functionals of the background fields linear in the infinitesimal transformation parameters. These functionals should obey the Lie algebra relations of anomalous symmetries. (These are the WZ conditions.) The anomalies are defined modulo so-called trivial anomalies which are variations of local functionals of the fields. An advantage of this method is that it
requires neither a specification of the classical theory nor details of the quantization procedure. 

The anomalous symmetries which will be considered in this work include local Carroll boosts and local Weyl rescalings. Since the symmetry between space and time directions is broken in Carrollian theories, the corresponding geometric fields can be scaled differently. This difference is described by an anisotropy parameter $z$ (also known as Lifshitz parameter or dynamical critical exponent) which can take any real value; for Weyl anomalies of anisotropic (Lifshitz) scaling in non-Carrollian settings see \cite{Baggio:2011ha,Arav:2014goa}. Carroll boosts and anisotropic rescalings form the conformal Carroll algebra of level $2/z$, see \cite{Duval:2014lpa}. This algebra is realized in asymptotically plane-wave spacetimes \cite{Despontin:2025dog_new}. Central extensions of this algebra have been classified in \cite{Gao15022011}. There is a single central charge for arbitrary $z$, while more extensions appear for $z=1,0,-1$, known as BMS$_3$, twisted warped Virasoro, and BMS$_2$ algebras, respectively.

In this paper, we solve the WZ conditions for all values of $z$ and thus find all Weyl and boost anomalies up to mass dimensions 2. We further derive the anomalous effective actions and anomalous Ward identities and find anomalous currents. We use this input to identify the anomaly coefficients with central charges. We find anomaly counterparts for all central charges except for one (for $z=-1$) which is related to a zero mode of the energy-momentum tensor if the spatial coordinate is compact. 

Particular values of $z$ have been addressed before. For $z=0$, anomalies of warped CFTs \cite{Hofman:2011zj,Detournay:2012pc} were analyzed by Jensen~\cite{Jensen:2017tnb}; we confirm the results of this paper and find a mixed Weyl-boost anomaly which was not considered there. Our methods are similar to, and were partly inspired by, Jensen's work. Anomalies in the warped limit of Lifshitz theories were studied in~\cite{Copetti:2019ooe}. For $z=1$, the Weyl anomaly of BMS$_3$-invariant field theories was derived from the centrally extended BMS$_3$ energy-momentum tensor algebra in~\cite{Bagchi:2021gai}, and Weyl and boost anomalies were classified using BRST methods in~\cite{Delfante:2026qxe}, see the Note added at the end of Section~\ref{sec:conclu} for a comparison with our results.

While our analysis is purely field theoretical, a key motivation to study Carrollian CFTs in 2D comes from flat space holography, where Einstein gravity in three dimensions provides a relatively simple setup that has asymptotic symmetries identical to Carroll conformal symmetries in 2D, which form the BMS$_3$ algebra. The associated symmetry generators are known as ``superrotations'' [generating diff$(S^1)$, with generators denoted by $L$] and  ``supertranslations'' [generating an abelian ideal of the asymptotic symmetry algebra, with generators denoted by $M$]. Without central extension, these asymptotic symmetries were obtained in \cite{Ashtekar:1996cd}. Barnich and Comp{\`e}re discovered a mixed cocycle between supertranslations and superrotations \cite{Barnich:2006av}. The more familiar Virasoro cocycle between superrotations arises for topologically massive gravity (including conformal gravity) \cite{Bagchi:2012yk}. In the examples so far, the supertranslations were (quasi-)primaries of weight 2. However, it is possible to change their weight to 1 \cite{Donnay:2015abr,Afshar:2016wfy,Donnay:2016ejv,Afshar:2016kjj} or to any other value $1+z$, thereby introducing an anisotropy scale parameter $z\neq1$ \cite{Grumiller:2019fmp}. The twist cocycle appeared in holographic contexts in Rindler holography \cite{Afshar:2015wjm} and the flat space limit of the SYK/JT correspondence \cite{Afshar:2019axx}. Finally, the case $z=-1$ (BMS$_2$) arises also in flat space JT gravity \cite{Afshar:2021qvi}. 

Our analysis is relevant for all the holographic examples above and allows one to discuss not only the breaking of classical symmetries by quantization but also the case of so-called classical anomalies \cite{Toppan:2001qb}, which appear when classical Noether charges close in a centrally extended algebra. This situation is quite common in holography, see \cite{Brown:1986nw} for the seminal example in addition to the numerous examples mentioned above. Carrollian anomalies in 2D were analyzed from the holographic perspective in \cite{Campoleoni:2022wmf,Delfante:2026qxe}.

This paper is organized as follows. In the next Section, we introduce the main elements of Carrollian geometry, define symmetry transformations and present the centrally extended conformal Carroll algebra. The Weyl and boost anomalies are computed by solving the WZ conditions in Section \ref{sec:WZ}. The actions corresponding to these anomalies are obtained in Section \ref{sec:actions} while the anomalous Ward identities and currents are studied in Section \ref{sec:Ward}. The anomaly coefficients are identified with central charges in Section \ref{sec:central}. Section \ref{sec:conclu} contains some concluding remarks. Technical details are collected in Appendices \ref{sec:appA} and \ref{sec:appBoostWeylAnoma}.  In Appendix \ref{sec:diffan} we present some results on the diffeomorphism anomalies.  


\section{Carrollian symmetries}\label{sec:sym}

Carrollian geometry has been studied from various perspectives since its inception \cite{Levy1965,SenGupta1966OnAA}, see e.g.~\cite{Hartong:2015xda,Bergshoeff:2017btm,Figueroa-OFarrill:2022mcy,Ciambelli:2025unn} and the reviews~\cite{Bergshoeff:2022eog,deBoer:2023fnj,Bagchi:2025vri,Ruzziconi:2026bix}. To define a Carrollian geometry in 2D one has to fix a clock vector $\vvv^\mu$ and a one-form $\hhh_\mu $ which describes a metric on spatial slices. We will denote dual quantities by $\nnn_\mu$ and $\www^\mu$, respectively. They satisfy the relations
\begin{equation}
 \www^\mu\hhh_\mu = \vvv^\mu\nnn_\mu = 1 \qquad\qquad \www^\mu\nnn_\mu = \vvv^\mu\hhh_\mu = 0\,. \end{equation}
We also need a metric
\begin{equation}
    \ga_{\mu \nu} =\hhh_\mu\hhh_\nu +\nnn_\mu\nnn_\nu \qquad\qquad \ga^{\mu \nu} =\www^\mu\www^\nu +\vvv^\mu\vvv^\nu\qquad\qquad \ga = \operatorname{det}\ga_{\mu\nu}
    \end{equation}
and Levi-Civita tensors
\begin{equation}
    \varepsilon_{\mu \nu} =\hhh_\mu\nnn_\nu -\hhh_\nu\nnn_\mu = \sqrtgamma \,\epsilon_{\mu\nu}\qquad\qquad \varepsilon^{\mu \nu} = \www^\mu \vvv^\nu - \www^\nu \vvv^\mu = \frac{\epsilon^{\mu\nu}}{\sqrtgamma }
\end{equation}
where $\epsilon_{\mu\nu}$ and $\epsilon^{\mu\nu}$ denote the Levi-Civita symbols. Other useful notations are
\begin{equation}
    \HHH = \varepsilon^{\mu\nu}\partial_\mu\hhh_\nu\qquad\qquad \NNN = \varepsilon^{\mu\nu}\partial_\mu\nnn_\nu\qquad \qquad \Gamma^{\mu}_{~\nu \rho} = \www^\mu \partial_\rho\hhh_\nu + \vvv^\mu \partial_\rho\nnn_\nu\,.
\end{equation}
In the formula above, $\Gamma^{\mu}_{~\nu \rho}$ is a Christoffel symbol defining a metric compatible connection. This quantity is not diffeomorphism covariant. It will be used exclusively to write down expressions for diffeomorphism anomalies, see Appendix \ref{sec:diffan}. We will also use shorthand notations for the derivatives of any scalar field $O$
\begin{equation}
    \primederiv{O}  = \www^\mu\partial_\mu O\qquad\qquad \dotderiv{O}  = \vvv^\mu\partial_\mu O\,.
\end{equation}

Under infinitesimal diffeomorphisms parametrized by $\xi^\mu$, Carroll boosts parametrized by $\psi$, and anisotropic Weyl rescalings parametrized by $\lambda$, the fundamental fields change as
\begin{equation}
    \begin{aligned}
        \delta_{\chi} \hhh_\mu &= \mathcal{L}_{\xi}\hhh_\mu + \lambda \hhh_\mu &  \delta_{\chi} \www^\mu =& \mathcal{L}_{\xi}\www^\mu + \psi \vvv^\mu - \lambda \www^\mu \\
     \delta_{\chi}\nnn_\mu &= \mathcal{L}_{\xi}\nnn_\mu - \psi \hhh_\mu + z\lambda \nnn_\mu&\delta_{\chi} \vvv^\mu =& \mathcal{L}_{\xi}\vvv^\mu - z\lambda \vvv^\mu\label{eq:background_infinitesimal_variation}
    \end{aligned}
\end{equation}
where $\chi = (\xi^\mu, \lambda,\psi)$ and $\mathcal{L}_\xi$ is the Lie derivative along $\xi$. We extend the action of $\mathcal{L}_\xi$ to non-tensorial objects as if they were tensors. The anisotropic Weyl transformations can be understood as linear combinations of the two independent Carroll--Weyl transformations \cite{Delfante:2026ads}. For example, $\mathcal{L}_\xi \Gamma_{~\mu\nu}^\mu=\xi^\rho \partial_\rho \Gamma_{~\mu\nu}^\mu + (\partial_\nu \xi^\rho)\Gamma_{~\mu\rho}^\mu$.

The transformed fields $\nnn+\delta \nnn$ and $\hhh+\delta \hhh$ should obey the same transformation rules as above. This requirement fixes the following transformation rules for the parameters $\chi$
\begin{equation}
    \begin{aligned}
    \delta_{\chi_1}\xi_2^\mu &= \mathcal{L}_{\xi_1}\xi_2^\mu   
    \qquad\qquad
    \delta_{\chi_1}\lambda_2 = \mathcal{L}_{\xi_1}\lambda_2 - \mathcal{L}_{\xi_2}\lambda_1 
    \\
    \delta_{\chi_1}\psi_2 &= \mathcal{L}_{\xi_1}\psi_2 - \mathcal{L}_{\xi_2}\psi_1 + \left(1-z \right)\left(\psi_1\lambda_2 - \psi_2\lambda_1\right)\,.
    \label{trafosofchi}
    \end{aligned}
\end{equation}

Anisotropic Weyl rescalings and Carroll boosts form the conformal Carroll algebra of level $2/z$ according to the nomenclature of \cite{Duval:2014lpa}. It can be realized by the vector fields \cite{Afshar:2024llh}
\begin{eqnarray}
    L_n=-z(n+1) \vary^n \vart \partial_\vart-\vary^{n+1} \partial_\vary \qquad \qquad M_m=-\vary^m \partial_\vart \label{eq:algebra_rep}
\end{eqnarray}
that satisfy the commutation relations
\begin{equation}
\begin{aligned}
    [L_n,L_m]&=(n-m)\,L_{n+m}\\
    [L_n,M_m]&=\left((n +1)z-m\right)M_{n+m}\\
    [M_n,M_m]&=0~. \label{notextended}
\end{aligned}
\end{equation}

In \cite{Gao15022011}, all central extensions of the $W(a,b)$ algebras
\begin{equation}
\begin{aligned}
    [L_n,L_m]&=(n-m)\, L_{n+m}\\
    [L_n,M_m]&=-(m+a+bn)\, M_{n+m}\\
    [M_n,M_m]&=0
\end{aligned}
\end{equation}
were found.\footnote{%
See also a related earlier work \cite{Ovsienko:1994im}.} 
We are interested in the case $a=b=-z$. From this work, we learn that for a generic $z$ there is a single cocycle yielding
\begin{equation}
\begin{aligned}
    [L_n,L_m]&=(n-m)\,L_{n+m} + \frac{c_L}{12}\,n(n^2-1)\,\delta_{n+m,0}\\
    [L_n,M_m]&=\left((n +1)z-m\right)M_{n+m}\\
    [M_n,M_m]&=0~. \label{eq:anyz_algebra}
\end{aligned}
\end{equation}
For specific values of $z$, there are more central charges.

For $z=1$, we have
\begin{equation}
\begin{aligned}
    [L_n,L_m]&=(n-m)\,L_{n+m} + \frac{c_L}{12}\,n(n^2-1)\,\delta_{n+m,0}\\
    [L_n,M_m^+]&=(n-m)\,M_{n+m}^+ + \frac{c_M}{12}\,n(n^2-1)\delta_{n+m,0}\\
    [M_n^+,M_m^+]&=0~. \label{eq:bms3_algebra}
\end{aligned}
\end{equation}
Here we introduced $M_m^+=M_{m+1}$. This is the best-studied case, the BMS$_3$ algebra, see \cite{Bagchi:2025vri,Ruzziconi:2026bix} and Refs.~therein. It corresponds to an ultrarelativistic contraction of the standard Lorentzian conformal algebra in 2D \cite{Bagchi:2010zz,Barnich:2012aw,Duval:2014uva}. Thus, this algebra is frequently referred to as the conformal Carroll algebra in 2D. 

Central extensions in the $z=-1$ case read 
\begin{equation}
\begin{aligned}
    [L_n,L_m]&=(n-m)L_{n+m} + \frac{c_L}{12}\,n(n^2-1)\,\delta_{n+m,0}\\
    [L_n,M_m^-]&=(-n-m)\,M_{n+m}^-+c_R\, n\, \delta_{n+m,0} - i c_{0}\,\delta_{n+m,0}\\
    [M_n^-,M_m^-]&=0~. \label{eq:bms2_algebra}
\end{aligned}
\end{equation}
with $M_m^-=M_{m-1}$. This is the BMS$_2$ algebra \cite{Afshar:2021qvi}.

For $z=0$ one has a twisted warped Virasoro algebra
\begin{equation}
\begin{aligned}
    [L_n,L_m]&=(n-m)\,L_{n+m} + \frac{c_L}{12}\,n(n^2-1)\,\delta_{n+m,0}\\
    [L_n,M_m]&=(-m)\,M_{n+m} \,-i c_{\kappa}\, n(n+1)\,\delta_{n+m,0}\\
    [M_n,M_m]&=\frac{c_{K}}{2}\,n\,\delta_{n+m,0}~. \label{eq:wcft2_algebra}
\end{aligned}
\end{equation}
While all three cocycles in the twisted warped Virasoro algebra are non-trivial, the one associated with $c_{\kappa}$ can be removed by a change of basis if $c_{K}\neq0$ but cannot be removed if $c_{K}=0$, see \cite{Arbarello:1988pr,Billig:2003} for the mathematical literature and \cite{Afshar:2015wjm,Afshar:2019axx} for a physics discussion in a Rindler/flat space holographic context.


\section{Carrollian anomalies through WZ conditions}\label{sec:WZ}
Suppose that there is a transformation group acting on background fields with local generators $\chi(\varx)$ as in the previous Section. If the variation of the one-loop effective action $W$ is local,
\begin{equation}
    \delta_\chi W=\int \dd^2x\,  A_\chi (\varx)\chi (\varx) \equiv \mathcal{A}(\chi) \label{defanomaly}
\end{equation}
we call it a quantum anomaly. If the transformation $\chi$ is a symmetry of the classical action, the variations of the one-loop action are local, see \cite{Bonora:2023soh}. Here, we do not consider any particular classical action. Thus, locality becomes a part of our definition of quantum anomalies. 

The variations have to satisfy Lie algebra commutation relations
\begin{equation}
    \left( \delta_{\chi_1}\delta_{\chi_2} -\delta_{\chi_2}\delta_{\chi_1}\right) W=\delta_{[\chi_1,\chi_2]}W
\end{equation}
By rewriting this equation in terms of anomalies one arrives at the WZ consistency conditions
\begin{equation}
    \delta_{\chi_1}\mathcal{A}(\chi_2) - \delta_{\chi_2}\mathcal{A}(\chi_1)=\mathcal{A}([\chi_1,\chi_2]) \label{WZconditions}
\end{equation}

The conditions \eqref{WZconditions} are
always satisfied when $\mathcal{A}$ is a variation of a local expression,
\begin{equation}
    \mathcal{A}_{\mathrm{triv}}(\chi)=\delta_\chi \int \dd^2 \varx\, B(\varx) \label{trivWZ}
\end{equation}
Such anomalies can be removed by subtracting local counterterms from the effective action. Trivial anomalies depend on the details of renormalization procedure and are thus non-universal. We will consider non-trivial anomalies only, that are solutions of \eqref{WZconditions} modulo trivial anomalies. In an approach to the anomalies based on BRST operators non-trivial anomalies correspond to cohomologies of a cochain complex. 

We will look for non-trivial solutions of the WZ conditions \eqref{WZconditions} in the form of polynomials constructed from the fields $\hhh,\nnn,\www,\vvv$ and derivatives which are linear in the transformation parameters $\chi$ integrated with an invariant volume element $\dd^2 \varx\, \sqrtgamma$. 

One can introduce a filtration in the space of the anomaly polynomials. Let us assign a mass dimension $+1$ to the derivative, dimension $0$ to $\hhh,\nnn,\www,\vvv,\lambda,\psi$ and dimension $-1$ to $\xi$. Since transformations \eqref{eq:background_infinitesimal_variation} do not change the dimension, the polynomials of different total dimension do not mix up in the WZ conditions.  We will find solutions of \eqref{WZconditions} up to mass dimension two. In a sense, this means that we will study a derivative expansion of the effective action. Note that in Lorentzian theories in 2D only the anomalies of mass dimension two appear.\footnote{%
This statement can be easily derived based on the heat kernel expansion \cite{Fursaev:2011zz}. These arguments require that the kinetic operator of quantum fields contains the same powers of derivatives, as the Dirac and Laplace operators, for example. This is not necessarily true in the Carrollian case.} 
This is not the case in Carrollian theories.

To proceed, we need commutators of the symmetry transformations, $\delta_{\chi_{[1,2]}}\equiv [\delta_{\chi_1},\delta_{\chi_2}]$. One can read off the commutators from \eqref{trafosofchi}.
\begin{equation}
\begin{aligned}
    \xi^{\mu}_{[1,2]}&=\mathcal{L}_{\xi_1} \xi_2^\mu
    \qquad\qquad \lambda_{[1,2]}=\mathcal{L}_{\xi_1}\lambda_2 - \mathcal{L}_{\xi_2}\lambda_1\\
     \psi_{[1,2]}&=\mathcal{L}_{\xi_1}\psi_2 - \mathcal{L}_{\xi_2}\psi_1 + \left(1-z \right)\left(\psi_1\lambda_2 - \psi_2\lambda_1\right)\,.\label{comutatorofchi}
\end{aligned}
\end{equation}

Fortunately, there are not so many possible anomaly polynomials in low dimensions. A detailed analysis of Weyl-boost anomalies up to mass dimension two is in Appendix \ref{sec:appBoostWeylAnoma}. The form and even number of non-trivial solutions of the WZ conditions \eqref{WZconditions} depend crucially on the value of the scaling parameter $z$.

In this paper we restrict our attention to boost and Weyl anomalies. On the one hand, since conformal Carroll algebras from the previous Section include just boost and Weyl generators (and do not include generic diffeomorphisms), just these anomalies should be sufficient to describe all central extensions. As we shall see below, this is indeed the case. Besides, since the diffeomorphism symmetry is not anomalous, the number of possible structures which may appear in the anomalies is greatly reduced. Note that the WZ conditions involving diffeomorphisms become conditions of the diffeomorphism invariance. However, in the course of our work we obtained some partial results on diffeomorphism anomalies which might be of interest.  
These results are briefly summarized in Appendix \ref{sec:diffan}. 

For generic $z$ there is a single mixed Weyl-boost anomaly,
\begin{equation}
  \mathcal{A}_L(\chi) = \frac{a_{L}}{24\pi}\int{\dd^2 \varx  \sqrtgamma \,\big(-\primederiv{\lambda}\HHH + \frac{\psi}{2}\HHH^2 \big)} = \frac{a_{L}}{24\pi}\int{\dd^2 \varx  \sqrtgamma\, \big[ \lambda\big(\primederiv{\HHH}+\HHH \NNN\big)+ \frac{\psi}{2}\HHH^2\big]}
  \label{eq:deltaW1}
\end{equation}
Here $a_L$ is an arbitrary parameter. To integrate by parts in \eqref{eq:deltaW1} we used the identity 
\begin{eqnarray}
    \int{\dd^2 \varx \sqrtgamma \,\primederiv{{O}}} &=& \int{\dd^2 \varx \sqrtgamma \left(-{O}\NNN\right)}\qquad \qquad \int{\dd^2 \varx \sqrtgamma\, \dotderiv{{O}}} = \int{\dd^2 \varx \sqrtgamma \left({O}\HHH\right)}\,. \label{integrationbyparts}
\end{eqnarray}
which is valid for any function $O$ of background fields. For $z=0$, this anomaly was found in \cite{Jensen:2017tnb} where also consistency of \eqref{eq:deltaW1} was demonstrated. The case of generic $z$ does not differ too much. Thus, we skip the calculations.

\subsection[Boost and Weyl anomalies for \texorpdfstring{$z=1$}{z=1}]{Boost and Weyl anomalies for \texorpdfstring{$\boldsymbol{z=1}$}{z=1}}\label{sec:anomz1}
For $z=1$ there is another Weyl-boost anomaly apart from \eqref{eq:deltaW1}. It reads
\begin{equation}
    \mathcal{A}_M(\chi) = \frac{a_{M}}{24\pi} \int{\dd^2 \varx  \sqrtgamma\, \big(\primederiv{\psi} \HHH + \dotderiv{\psi} \NNN \big)} =  -\frac{a_{M}}{24\pi} \int{\dd^2 \varx  \sqrtgamma \,\psi\big(\primederiv{\HHH}+\dotderiv{\NNN}  \big)}\,. 
    \label{eq:Wc2prime}
\end{equation}
To check consistency of this anomaly we compute keeping $z$ arbitrary
\begin{eqnarray}
    \delta_{\chi_1}\mathcal{A}_{{M}}(\chi_2) &=&  \frac{a_{M}}{24\pi}\int{\dd^2 \varx  \sqrtgamma  \,\left[ \left(-\mathcal{L}_{\xi_1} + \left(1+z\right)\lambda_1\right)\left(\primederiv{\psi}_2 \HHH + \dotderiv{\psi}_2 \NNN\right) \right.}\nonumber
    \\
     && + \left( 
    \mathcal{L}_{\xi_1}(\primederiv{\psi}_2) - \primederiv{\left(\mathcal{L}_{\xi_2}\psi_1 \right)}+\psi_1\dotderiv{\psi}_2 - \primederiv{\psi}_2\lambda_1  + \left(1-z \right)\left( \primederiv{(\psi_1\lambda_2)}-\primederiv{(\psi_2\lambda_1)} \right)  \right)\HHH\nonumber\\
&& +
    \left(\mathcal{L}_{\xi_1}(\dotderiv{\psi}_2) -\dotderiv{\left(\mathcal{L}_{\xi_2}\psi_1 \right)}  -z\dotderiv{\psi}_2\lambda_1+\left(1-z\right)\left( \dotderiv{(\psi_1\lambda_2)}-\dotderiv{(\psi_2\lambda_1)} \right) \right)\NNN \nonumber
     \\
    && \left.+ \primederiv{\psi}_2 \left(\mathcal{L}_{\xi_1}\HHH - z\lambda_1 \HHH - \dotderiv{\lambda}_1\right) + \dotderiv{\psi}_2 \left( \mathcal{L}_{\xi_1} \NNN - \lambda_1 \NNN - \psi_1 \HHH + \dotderiv{\psi}_1 + z\primederiv{\lambda}_1  \right)\right] \nonumber
    \\
    &=&\frac{a_{M}}{24\pi}\int{\dd^2 \varx  \sqrtgamma \left[-\primederiv{\left(\mathcal{L}_{\xi_2}\psi_1\right)} \HHH-\dotderiv{\left(\mathcal{L}_{\xi_2}\psi_1\right)} \NNN 
    -\dotderiv{\lambda}_1\primederiv{\psi}_2 +z\primederiv{\lambda}_1\dotderiv{\psi}_2 + \dotderiv{\psi}_1 \dotderiv{\psi}_2 \right.} \nonumber\\
    && \left.+\left(1-z\right)\left( \primederiv{(\psi_1\lambda_2)}-\primederiv{(\psi_2\lambda_1)} \right) \HHH +\left(1-z\right)\left( \dotderiv{(\psi_1\lambda_2)}-\dotderiv{(\psi_2\lambda_1)} \right) \NNN \right] \,.\label{eq:delta1delta2Wcm}
\end{eqnarray}
This yields
\begin{eqnarray}
    &&\delta_{\chi_1}\mathcal{A}_M(\chi_2)-\delta_{\chi_2}\mathcal{A}_M(\chi_1)=\frac{a_{M}}{24\pi}\int{\dd^2 \varx  \sqrtgamma \,\left[\primederiv{\left(\mathcal{L}_{\xi_2}\psi_1 - \mathcal{L}_{\xi_1}\psi_2\right)} \HHH
    +\dotderiv{\left(\mathcal{L}_{\xi_2}\psi_1 - \mathcal{L}_{\xi_1}\psi_2\right)} \NNN   \right]}\nonumber 
    \\
    &&\qquad+\frac{a_{M}}{24\pi}\int{\dd^2 \varx  \sqrtgamma \,\left[\left(\primederiv{\psi}_1\dotderiv{\lambda}_2-z\primederiv{\lambda}_2\dotderiv{\psi}_1\right) + \left(z\primederiv{\lambda}_1\dotderiv{\psi}_2 - \dotderiv{\lambda}_1\primederiv{\psi}_2 \right) \right]} \,.\label{eq:v1commutatorWcm}
\end{eqnarray}
A crucial observation is that for $z=1$ the second line in \eqref{eq:v1commutatorWcm} is a total derivative. Indeed,
\begin{eqnarray}
   \int{\dd^2 \varx  \sqrtgamma \,\left[\left(\primederiv{\psi}_1\dotderiv{\lambda}_2-z\primederiv{\lambda}_2\dotderiv{\psi}_1\right) + \left(z\primederiv{\lambda}_1\dotderiv{\psi}_2 - \dotderiv{\lambda}_1\primederiv{\psi}_2 \right) \right]} \stackrel{z=1}{=}\int{\dd\left(\psi_1 \dd \lambda_2 + \lambda_1 \dd \psi_2\right)} 
\end{eqnarray}
Therefore,
\begin{eqnarray}
  && \delta_{\chi_1}\mathcal{A}_M(\chi_2)-\delta_{\chi_2}\mathcal{A}_M(\chi_1)\nonumber\\
  &&\qquad \stackrel{z=1}{=}\frac{a_{M}}{24\pi}\int{\dd^2 \varx  \sqrtgamma \left(\primederiv{\psi}_{[1,2]} \HHH
    +\dotderiv{\psi}_{[1,2]} \NNN   \right)} = \mathcal{A}_M([\chi_1,\chi_2])\,. \label{eq:v2commutatorWcm}
\end{eqnarray}
The anomaly \eqref{eq:Wc2prime} is consistent iff $z=1$. Non-triviality of this anomaly is demonstrated in Appendix \ref{sec:appBoostWeylAnoma}.

\subsection[Boost and Weyl anomalies for \texorpdfstring{$z=-1$}{z=-1}]{Boost and Weyl anomalies for \texorpdfstring{$\boldsymbol{z=-1}$}{z=-1}}\label{sec:anomz-1}

For $z=-1$ there is a pure Weyl anomaly. It reads
\begin{eqnarray}
    \mathcal{A}_{R}(\chi) = \frac{a_R}{2\pi}\int{\dd^2  \varx \sqrtgamma \,\lambda}\,.\label{eq:Wc1prime}
\end{eqnarray}
One easily obtains that
\begin{equation}
    \delta_{\chi_1}\mathcal{A}_{R}(\chi_2)=\frac{a_R}{2\pi}\int{\dd^2 \varx  \sqrtgamma\, \left(-\mathcal{L}_{\xi_2}\lambda_1 + \left(1+z\right)\lambda_1\lambda_2 \right)}
\end{equation}
and
\begin{eqnarray}
\delta_{\chi_1}\mathcal{A}_{R}(\chi_2)-\delta_{\chi_2}\mathcal{A}_{R}(\chi_1)&=&\frac{a_R}{2\pi}\int{\dd^2 \varx \sqrtgamma\,  \lambda_{[1,2]}}=\mathcal{A}_R([\chi_1,\chi_2])
\end{eqnarray}
Thus, \eqref{eq:Wc1prime} is consistent for any $z$. However, for all values of $z$ except for $z=-1$ it is given by a variation of the following local functional
\begin{eqnarray}
    \frac{a_R}{2\pi} \frac{1}{1+z} \int{\dd^2 \varx  \sqrtgamma }\,.
\end{eqnarray}
so that $\mathcal{A}_R$ is non-trivial for $z=-1$ only.

\subsection[Boost and Weyl anomalies for \texorpdfstring{$z=0$}{z=0}]{Boost and Weyl anomalies for \texorpdfstring{$\boldsymbol{z=0}$}{z=0}}\label{sec:anomaz0}

There are two extra anomalies for $z=0$. The first one reads
\begin{eqnarray}
    \mathcal{A}_{K}(\chi) = 
         \frac{a_{K}}{8\pi}\int{\dd^2 \varx  \sqrtgamma \,\psi}\,. 
\end{eqnarray}
This anomaly was found in \cite{Jensen:2017tnb}. By slightly generalizing the computations in that paper one can show that this anomaly is consistent for $z=0$ only. 

The other anomaly has the following form
\begin{eqnarray}
    \mathcal{A}_{\kappa}(\chi) &=& \frac{a_{\kappa}}{2\pi}\int{\dd^2 \varx  \sqrtgamma \, \left(\primederiv{\lambda} - \psi \HHH \right)} =  -\frac{a_{\kappa}}{2\pi}\int{\dd^2 \varx  \sqrtgamma  \,\left( \lambda \NNN + \psi \HHH\right)}\,.
    \label{eq:kappa_anomaly}
\end{eqnarray}
This anomaly was not considered in \cite{Jensen:2017tnb}.  The variation of \eqref{eq:kappa_anomaly} is given by
\begin{eqnarray}
    \delta_{\chi_1}\mathcal{A}_{\kappa}(\chi_2)&=& \frac{a_{\kappa}}{2\pi}\int{\dd^2 \varx  \sqrtgamma \,\left[\left(-\mathcal{L}_{\xi_1}+\left(1+z\right)\lambda_1\right)\left(\primederiv{\lambda}_2-\psi_2 \HHH\right)\right.} \nonumber
    \\
    &&\left. +\mathcal{L}_{\xi_1}\primederiv{\lambda}_2 - \primederiv{\left(\mathcal{L}_{\xi_2}\lambda_1\right)} +\psi_1\dotderiv{\lambda}_2 - \lambda_1\primederiv{\lambda}_2\right.\nonumber
    \\
    &&\left. -\left(\mathcal{L}_{\xi_1}\psi_2 - \mathcal{L}_{\xi_2}\psi_1 + \left(1-z \right)\left(\psi_1\lambda_2 - \psi_2\lambda_1\right)\right)\HHH \right.\nonumber
    \\
    && -\psi_2 \left( \mathcal{L}_{\xi_1} \HHH - z\lambda_1\HHH - \dotderiv{\lambda}_1\right)\bigg]\nonumber
    \\
    &=&\frac{a_{\kappa}}{2\pi}\int{\dd^2 \varx \sqrtgamma \left[-\primederiv{\left(\mathcal{L}_{\xi_2}\lambda_1\right)}-\left(-\mathcal{L}_{\xi_2}\psi_1 -\left(1-z\right)\psi_2\lambda_1\right)\HHH \right.}\nonumber
    \\
    &&+\left(\psi_1\dotderiv{\lambda}_2 + \psi_2\dotderiv{\lambda}_1\right)-\left(\psi_1\lambda_2+\psi_2\lambda_1\right)\HHH +z\left(\lambda_1\primederiv{\lambda}_2 + \psi_1\lambda_2 \HHH\right)\bigg]
    \label{eq:delta1delta2_kappa}
    \end{eqnarray}
    so that
    \begin{eqnarray}
    &&\delta_{\chi_1}\mathcal{A}_{\kappa}(\chi_2)-\delta_{\chi_2}\mathcal{A}_{\kappa}(\chi_1)=
    \frac{a_{\kappa}}{2\pi}\int \dd^2 \varx  \sqrtgamma 
    \left[ \primederiv{\left(\mathcal{L}_{\xi_1}\lambda_2 - \mathcal{L}_{\xi_2}\lambda_1   \right)} \right. \nonumber\\
    && \qquad\left. -\left(\mathcal{L}_{\xi_1}\psi_2 - \mathcal{L}_{\xi_2}\psi_1 + \left(1-z \right)\left(\psi_1\lambda_2 - \psi_2\lambda_1\right)\right)\HHH +z \left(\lambda_1\primederiv{\lambda}_2 - \lambda_2\primederiv{\lambda}_1 + \left(\psi_1\lambda_2-\psi_2\lambda_1 \right)\HHH\right) \right]\nonumber \\
    &&\qquad =\frac{a_{\kappa}}{2\pi} \int{\dd^2 \varx \sqrtgamma \left(\primederiv{\lambda}_{[1,2]}-\psi_{[1,2]} \HHH\right)} + \mathcal{O}\left(z\right)\nonumber\\
    &&\qquad =\mathcal{A}_{\kappa}([\chi_1,\chi_2])+\mathcal{O}\left(z\right)\,.
\end{eqnarray}
We conclude that $\mathcal{A}_\kappa$ is consistent iff $z=0$. The non-triviality of this anomaly is demonstrated in Appendix \ref{sec:appBoostWeylAnoma}.


\section{Anomalous actions}\label{sec:actions}

Knowing the anomalies, one can compute the change of the effective action under finite transformations of the anomalous symmetry group. Consider a one-parameter subgroup 
\begin{equation}
    \mathfrak{g}(\tau) = \exp(\tau  \ell_\chi)\label{gtau}
\end{equation}
with $\tau\in [0,1]$ and $\ell_{\chi}$ being a generator of infinitesimal transformation. Obviously, 
\begin{equation}\frac{\dd}{\dd \tau}\mathfrak{g}(\tau)=\ell_\chi \mathfrak{g}(\tau) \,.
\end{equation} Let $\phi$ denote collectively all background fields on which the generators $\ell_\xi$ are linearly represented, $\ell_\chi\phi=\delta_\chi \phi$. Then
\begin{equation}
    \phi (\tau) =\mathfrak{g}(\tau)\phi(0) \label{phitau}
\end{equation}
is a trajectory in the space of fields satisfying
\begin{equation}
    \frac{\dd}{\dd \tau} \phi(\tau) =
    \ell_\chi \phi(\tau)=\delta_\chi \phi(\tau) 
\end{equation}
so that
\begin{equation}
    \frac{\dd}{\dd \tau} W\left(\phi(\tau)\right) =\mathcal{A}(\phi(\tau),\chi) \label{ddtauW}
\end{equation}
where we restored dependence of the anomaly on background fields. Equation \eqref{ddtauW} is an ordinary differential equation yielding
\begin{equation}
    W(\phi(1)) - W(\phi(0)) =\int_0^1 \dd \tau\, \mathcal{A}(\phi(\tau),\chi)\equiv \mathcal{W}\,. \label{W10}
\end{equation}

Sometimes, to arrive at a given point on the group manifold it is more convenient to combine several one-parameter subgroups instead of going via a straight line. The result will not depend on a particular trajectory and will be defined solely by the initial and final points. This is guaranteed by the WZ conditions (at least as long as we move inside a simply connected patch of the group manifold). In such a case, Eq.~\eqref{W10} should be applied several times as well. We will first make a coordinate transformation, then a Weyl rescaling, and then a boost. 

Let us denote by $\widetilde{\hhh},\widetilde{\nnn},\widetilde{\www},\widetilde{\vvv}$ the fields transformed by the sequence of symmetry transformations described in the previous paragraph. Then
    \begin{equation}
    \widetilde{\hhh}_\mu(\varTilx) = e^\lambda \hhh_\nu \jac^\nu_{~\mu} \qquad\qquad
\widetilde{\nnn}_\mu(\varTilx)=\big(e^{z \lambda}\nnn_\nu-\psi e^\lambda \hhh_\nu\big)\jac^\nu_{~\mu}\,. \label{eq:hat_hn}
    \end{equation}
where 
\begin{eqnarray}
  \jac^\mu_{~\nu}=\frac{\partial \varx^\mu}{\partial \varTilx^\nu} \qquad\qquad (\jac^{-1})^\mu_{~\nu}=\frac{\partial \varTilx^\mu}{\partial \varx^\nu}\,.
\end{eqnarray}
By using the relations $\www^\mu \hhh_\mu = \vvv^\mu\nnn_\mu = 1$ and $\www^\mu\nnn_\mu = \vvv^\mu \hhh_\mu = 0$ we find
    \begin{equation}
    \widetilde{\www}^\mu(\varTilx) =(\jac^{-1})^\mu_{~\nu}\big(e^{-\lambda}\www^\nu+\psi e^{-z \lambda}\vvv^\nu \big) \qquad\qquad
    \widetilde{\vvv}^\mu(\varTilx)= (\jac^{-1})^{\mu}_{~\nu}e^{-z \lambda}\vvv^\nu\,.\label{eq:hat_vw}
\end{equation}
Finite symmetry transformations of composite fields are given in Appendix \ref{sec:appA}, see Eq.~\eqref{eq:NandNH_transformation}.

The functional \eqref{W10} depends on both transformed and untransformed fields, $\mathcal{W}(\widetilde{\hhh},\widetilde{\nnn};\hhh,\nnn)$. As a function of the transformed fields, it has to satisfy the anomaly relations
\begin{equation}
    \delta_{\widetilde\chi}\mathcal{W}(\widetilde{\hhh},\widetilde{\nnn};\hhh,\nnn)=\mathcal{A}(\widetilde{\hhh},\widetilde{\nnn};\widetilde{\chi}) \label{tildeanomalyequation}
\end{equation}
under the transformations as in \eqref{eq:background_infinitesimal_variation} but in new variables, namely
\begin{equation}
    {\delta}_{\widetilde\chi}\widetilde{\hhh}_\mu=\mathcal{L}_{\widetilde\xi} \widetilde{\hhh}_\mu +\widetilde\lambda \widetilde{\hhh}_\mu
    \qquad\qquad{\delta}_{\widetilde\chi}\widetilde{\nnn}_\mu=\mathcal{L}_{\widetilde\xi} \widetilde{\nnn}_\mu -\widetilde\psi \widetilde{\hhh}_\mu+z\widetilde\lambda\widetilde{\nnn}_\mu\label{tildetrafo12}
\end{equation}
and ${\delta}_{\chi}\varTilx^\mu=-\widetilde{\xi}^\mu$. There is, however, a caveat. After integration of the anomaly, one obtains $\mathcal{W}$ as a function of $\chi,\hhh,\nnn$ rather than of $\widetilde{\hhh},\widetilde{\nnn},\hhh,\nnn$. Thus, one should rewrite the transformations \eqref{tildetrafo12} in terms of the former fields. This is done by setting $\delta_{\widetilde\chi}\hhh_\mu=\delta_{\widetilde\chi}\nnn_\mu=0$ and 
\begin{eqnarray}
    {\delta}_{\widetilde\chi} \jac^\mu_{~\nu}=\jac^{\mu}_{~\rho}\partial_\nu \widetilde\xi^\rho\qquad\qquad {\delta}_{\widetilde\chi} \lambda = \widetilde\lambda\qquad\qquad {\delta}_{\widetilde\chi} \psi = \widetilde\psi - \widetilde\lambda \psi\left(1-z\right)\,.
\end{eqnarray}
These equations describe a pushforward of infinitesimal transformation rules by the same sequence of group transformations as we applied above to the fields.

Integrating Weyl and boost anomalies is relatively simple. Since one has to integrate over several one-parameter groups, we present an explicit formula here
\begin{equation}
    \mathcal{W}=\int_0^1\dd \sigma\int_0^1 \dd \tau \, \mathcal{A}(\widetilde{\phi}(\tau\lambda,\sigma\psi),\chi)
\end{equation}
where the fields $\widetilde{\phi}$ are defined through \eqref{eq:hat_hn}. Thus, the anomalous action for Weyl and boost anomalies reads
\begin{equation}
\begin{aligned}
    \mathcal{W}& = \delta^z_0 \left[\frac{a_{K}}{8\pi}\int{\dd^2 \varx  \sqrtgamma \,\psi e^{\lambda}} +\frac{a_{\kappa}}{2\pi}\int{\dd^2 \varx \sqrtgamma \left(\primederiv{\lambda}-\psi e^{\lambda} \left(\HHH-\dotderiv{\lambda}\right) \right)}\right]
    \\
    &+ \delta^z_{-1}\frac{a_R}{2\pi}\int{\dd^2 \varx  \sqrtgamma \,\lambda } 
    \\
    & +\delta^z_1 \frac{a_{M}}{24\pi}\int{\dd^2 \varx  \sqrtgamma \left( \HHH\primederiv{\psi} + \NNN\dotderiv{\psi}  + \frac{(\dotderiv{\psi})^2}{2}\right)}
    \\&+\frac{a_{L}}{24\pi}\int{\dd^2 \varx \sqrtgamma \left(-\HHH\primederiv{\lambda}+\frac{1}{2}\primederiv{\lambda}\dotderiv{\lambda} + \frac{\psi}{2}e^{\lambda\left(1-z\right)}\left(\HHH-\dotderiv{\lambda}\right)^2\right)} \,.
\label{eq:mathcalW}
\end{aligned}
\end{equation}
The action \eqref{eq:mathcalW} is local since it is written in terms of transformation parameters instead of transformed fields. To eliminate $\lambda$ one can use Eq.~\eqref{eq:NandNH_transformation}, $\widetilde{\HHH}=e^{-z \lambda}(\HHH-\dotderiv{\lambda})$, which is a differential equation for $\lambda$. Thus, $\lambda$ depends nonlocally on $\widetilde{\HHH}$. Similarly, Eq.~\eqref{eq:NandNH_transformation} can be used to eliminate $\psi$, which also depends nonlocally on $\widetilde{\HHH}$ (and $\widetilde{\NNN}$).


\section{Anomalous Ward identities and currents}\label{sec:Ward}

It is convenient to introduce here a condensed notation for the anomalies
\begin{eqnarray}
    \mathcal{A}(\chi)=\frac{1}{2\pi} \int \dd^2 \varx \sqrtgamma\, \left(\lambda \RRR +\psi \BBB\right)\,.\label{eq:anomalous_variation_parametrization}
\end{eqnarray}

Let us consider a variation of the one-loop effective action with respect to background fields $(\hhh_\mu,\nnn_\nu)$
\begin{eqnarray}
    \delta W = -\frac{1}{2\pi}\int{\dd^2 \varx  \sqrtgamma }\, \big(\HH^\mu \delta \hhh_\mu + \NN^\mu \delta\nnn_\mu \big)
    \,. \label{eq:general_deltaW}
\end{eqnarray}
To be able to compare this variation to the anomalies we restrict the variations $\delta\hhh_\mu$ and $\delta\nnn_\mu$ to anomalous symmetry variations with the parameters $\chi = (\xi^\mu, \lambda, \psi)$. After integrating by parts, we find
\begin{eqnarray}
    \delta_\chi W &=& -\frac{1}{2\pi}\int{\dd^2 \varx  \sqrtgamma } \,\Big[ \lambda \big(\hhh_\mu \HH^\mu +zn_\mu \NN^\mu \big) - \psi \hhh_\mu \NN^\mu  \nonumber
    \\
    &&\quad +\xi^\mu \Big(\varepsilon_{\mu\nu}\big(\HHH\HH^\nu+\NNN\NN^\nu\big)-\hhh_\mu\frac{1}{\sqrtgamma }\partial_\nu\big(\sqrtgamma \HH^\nu\big) -\nnn_\mu\frac{1}{\sqrtgamma }\partial_\nu\big(\sqrtgamma \NN^\nu\big) \Big) \bigg] \,.\label{anothervariationofW}
\end{eqnarray}
Equating the right-hand sides of \eqref{eq:anomalous_variation_parametrization} and \eqref{anothervariationofW} yields the Ward identities
\begin{equation}
\begin{aligned}
\frac{1}{\sqrtgamma} \partial_\mu\left(\sqrtgamma\,  \HH^\mu\right)-\nnn_\mu\left(\HHH \HH^\mu+\NNN \NN^\mu\right) & = 0 
\\
\frac{1}{\sqrtgamma } \partial_\mu\left(\sqrtgamma\,  \NN^\mu\right)+\hhh_\mu\left(\HHH \HH^\mu+\NNN \NN^\mu\right) & = 0  
\\
\hhh_\mu \NN^\mu & = \BBB 
\\
\hhh_\mu \HH^\mu +zn_\mu \NN^\mu& = -\RRR \,. \label{eq:ward_id}
\end{aligned}
\end{equation}

Let us define two temporal components of the energy-momentum tensor as
\begin{eqnarray}
    \Ta &\equiv&\nnn_\mu \HH^\mu\qquad \qquad \Tb\equiv\nnn_\mu \NN^\mu\label{eq:first_convention}
\end{eqnarray}
and the spatial components as
\begin{eqnarray}
    \hhh_\mu \NN^\mu = \BBB\qquad \qquad \hhh_\mu \HH^\mu = - \RRR - z\Tb \,. 
\end{eqnarray}

On specific (flat) configurations of background fields with $\nnn\equiv \nnn_\mu \dd \varx^\mu=\dd\vart $ and $\hhh\equiv \hhh_\mu \dd \varx^\mu=\dd\vary $ many relevant invariants vanish, $\NNN=\HHH=0$, so that 
\begin{equation}
    \BBB=\delta^z_{0}\frac{a_{K}}{4} \qquad\qquad \RRR=\delta^z_{-1}a_R
\end{equation}
and the first two equations of Eq.~\eqref{eq:ward_id} simplify to
\begin{equation}
 \partial_{\vart} \Ta  = z\partial_{\vary} \Tb\qquad \qquad
\partial_{\vart}\Tb   = 0\,. \label{eq:flat_ward_id}
\end{equation}
Therefore, $\Tb$ does not depend on $\vart$, $\Tb \equiv \Tb(\vary)$ while $\Ta$ can only depend linearly on $\vart$, so that
\begin{equation}
    \Ta(\vart,\vary)  = \Ta^\star(\vary) + z \vart \frac{\dd}{\dd \vary}\Tb(\vary) \label{eq:Ta_star}
\end{equation}
for some function $\Ta^\star$ of $\vary$. 

Anomalous currents $\HH_A^\mu, \NN_A^\mu$ are defined through variation of the anomalous effective action exactly in the same way as the usual currents are defined in Eq.~\eqref{eq:general_deltaW} through variation of the full effective action 
\begin{equation}
    \delta \mathcal{W} = -\frac{1}{2\pi}\int \dd^2 \varx \sqrtgamma   \,\big(\HH^\mu_A \delta \hhh_\mu + \NN^\mu_A \delta\nnn_\mu \big)\,. \label{eq:general_deltaMathcalW}
\end{equation}
We will use the anomalous currents exclusively on flat configurations of background fields. After some algebra, one obtains
\begin{equation}
\begin{aligned}
\nnn_\mu \HH_A^\mu&=-\frac{a_{L}}{12}\left(\pprimederiv{\LA}-\frac{\left(\primederiv{\LA}\right)^2}{2}\right)- \delta^z_0 a_{\kappa}e^\LA \primederiv{\PS} -\delta^z_1 \frac{a_{M}}{12} \left(\primederiv{\PS}\dotderiv{\PS} + \pprimederiv{\PS} \right)
\\
\hhh_\mu \HH_A^\mu&=
-\delta^z_{-1} a_R\LA -\delta^z_0\left(\frac{a_{K}}{4}e^\LA\PS  - a_{\kappa} e^\LA \dotderiv{\PS} \right)+ \delta^z_1\frac{a_{M}}{12}\left( \dotprimederiv{\PS} + \frac{(\dotderiv{\PS})^2}{2}\right)
\\
\nnn_\mu \NN^\mu_A &=-\delta^z_{-1} a_R \LA -\delta^z_0\left(\frac{a_{K}}{4}e^\LA \PS  +a_{\kappa}\primederiv{\LA} \right) -\delta^z_1\frac{a_{M}}{12}\left(\dotprimederiv{\PS}+ \frac{(\dotderiv{\PS})^2}{2} \right)
\\
\hhh_\mu \NN_A^\mu &= \delta^z_1\frac{a_{M}}{12}\ddotderiv{\PS}\,.
\end{aligned} \label{eq:contracted_currents_v1}
\end{equation}


\section{Identification of anomaly coefficients with central charges}\label{sec:central}

There are two ways to calculate finite anomalous symmetry transformations of the components of the energy-momentum tensor. One is based on generalized Schwarzians of centrally extended conformal Carroll algebras. The other uses the anomalous action, Ward identities, and anomalous currents. Both ways should give identical results. This will allow us to identify anomaly coefficients with central charges. A complementary route, deriving BMS charge algebras directly from commutators of the Carrollian energy-momentum tensor, was developed in~\cite{Ecker:2026lel}. 

Let us consider a variation of the effective action $W$ depending on the transformed fields with respect to untransformed ones $\left(\hhh_\mu,\nnn_\nu\right)$, 
\begin{eqnarray}
\delta {W}( \widetilde{h},\widetilde{n} ) &=&-\frac{1}{2 \pi} \int \dd^2 \varTilx \sqrt{\widetilde{\gamma}}\,\big(\widetilde{\HH}^\mu \delta \widetilde{\hhh}_\mu+\widetilde{\NN}^\mu \delta \widetilde{\nnn}_\mu\big) \nonumber
\\
& =&-\frac{1}{2 \pi} \int \dd^2 \varx \sqrtgamma\,  e^{\LA\left(1+z\right)}\big(e^\LA \delta\hhh_\mu \jac^\mu{ }_\nu \widetilde{\HH}^\nu+\big(e^{z \LA}\delta\nnn_\mu-\PS e^\LA \delta\hhh_\mu\big) \jac^\mu{ }_\nu \widetilde{\NN}^\nu\big)\, .
\end{eqnarray}
Let us now use the equation $\mathcal{W}(\widetilde{\hhh},\widetilde{\nnn};\hhh,\nnn)=W(\widetilde{\hhh},\widetilde{\nnn})-W(\hhh,\nnn)$ together with definitions of the currents \eqref{eq:general_deltaW} and \eqref{eq:general_deltaMathcalW} to obtain the transformation laws
\begin{equation}
\begin{aligned}
 \jac^\mu{ }_\nu \widetilde{\HH}^\nu(\varTilx)&=e^{- \LA \left(2+z\right)}\left(\HH^\mu(\varx)+\HH_A^\mu\right)+e^{-\LA\left(1+2z\right)} \PS\left(\NN^\mu(\varx)+\NN_A^\mu\right) 
 \\
 \jac^\mu{ }_\nu \widetilde{\NN}^\nu(\varTilx)&=e^{-\LA\left( 1+2z\right)}\left(\NN^\mu(\varx)+\NN_A^\mu\right)\, .
 \end{aligned}
\end{equation}
Furthermore,
\begin{equation}
\begin{aligned}
     \widetilde{\nnn}_\mu \widetilde{\HH}^\mu(\varTilx) &= e^{-2 \LA}\left(\nnn_\mu \HH^\mu(\varx)+\nnn_\mu \HH_A^\mu\right)+ \PS e^{-\LA \left(1+z\right)}\left(\nnn_\mu \NN^\mu(\varx)+\nnn_\mu \NN_A^\mu\right)
 \\
 &\,\,\,-\PS e^{-\LA \left(1+z\right)}\left(\hhh_\mu \HH^\mu(\varx)+\hhh_\mu\HH_A^\mu\right)-\PS^2 e^{-2 z \LA}\left(\hhh_\mu \NN^\mu(\varx)+\hhh_\mu \NN_A^\mu\right)  
\\
     \widetilde{\nnn}_\mu \widetilde{\NN}^\mu(\varTilx) &= e^{-\LA\left(1+z\right)}\left(\nnn_\mu \NN^\mu(\varx)+\nnn_\mu \NN_A^\mu\right)-\PS e^{-2 z \LA}\left(\hhh_\mu \NN^\mu(\varx) +\hhh_\mu\NN_A^\mu\right) \label{eq:hath_hatNH}
 \end{aligned}
\end{equation}
By using the anomalous Ward identities \eqref{eq:ward_id} in Eq.~\eqref{eq:hath_hatNH} one obtains
\begin{equation}
\begin{aligned}
 \hatTa(\varTilx) &= e^{-2 \LA}\left(\Ta(\varx)+\nnn_\mu \HH_A^\mu\right)+\left(1+ z\right)\PS e^{-\LA \left(1+z \right)}\Tb(\varx)  
 \\
 &\,\,+\PS e^{-\LA \left(1+z \right)} \left(\RRR-\hhh_\mu \HH_A^\mu+\nnn_\mu \NN_A^\mu\right)-\PS^2 e^{-2 z \LA}\left(\BBB+\hhh_\mu \NN_A^\mu\right)  
 \\
\hatTb(\varTilx) &= e^{-\LA\left( 1+z\right)}\left(\Tb(\varx)+\nnn_\mu \NN_A^\mu\right)-\PS e^{-2 z \LA}\left(\BBB+\hhh_\mu \NN_A^\mu\right)\, . \label{eq:originalTP}
 \end{aligned}
\end{equation}

For our purposes, it will be sufficient to consider a restricted set of anomalous symmetry transformations, $(x,\nnn_\mu,\hhh_\mu)\to (\widetilde{x},\widetilde{\nnn}_\mu,\widetilde{\hhh}_\mu)$ such that for $x=(\vart,\vary)$ and $\widetilde{x}=(\varTilt,\varTily)$ one has $(\nnn,\hhh) = (\dd\vart,\dd\vary)$ and $(\widetilde{\nnn},\widetilde{\hhh}) = (\dd\varTilt,\dd\varTily)$. Here we used the notations $\nnn=\nnn_\mu \dd \varx^\mu$, $\hhh=\hhh_\mu \dd \varx^\mu$, $\widetilde{\nnn}=\widetilde{\nnn}_\mu \dd \varTilx^\mu $ and
$\widetilde{\hhh}=\widetilde{\hhh}_\mu \dd \varTilx^\mu $. By using \eqref{eq:hat_hn} one obtains
\begin{equation}
    \dd \varTily= e^\LA \dd \vary 
    \qquad\qquad
    \dd \varTilt=e^{z \LA}\dd \vart-\PS e^\LA \dd\vary \,. \label{eq:dd_varTilx}
\end{equation}
These equations imply
\begin{equation}
\begin{aligned}
    0&=e^\LA\frac{\partial \vary}{\partial \varTilt} =e^{z\LA}\frac{\partial \vart}{\partial \varTily}-\PS e^{\LA}\frac{\partial \vary}{\partial \varTily} 
    \\
    1&=e^\LA\frac{\partial \vary}{\partial \varTily} =e^{z\LA}\frac{\partial \vart}{\partial \varTilt}-\PS e^{\LA}\frac{\partial \vary}{\partial \varTilt} 
    \label{eq:dd_varTilx_v2}
\end{aligned}
\end{equation}
yielding finite coordinate transformations
\begin{equation}
    \vary = f(\varTily)\qquad \qquad \vart = \left( f^\prime(\varTily)\right)^{z}\varTilt + \jjj(\varTily) \label{eq:finite_coord}
\end{equation}
as well as Weyl and boost transformation parameters
\begin{equation}
\begin{aligned}
    \LA &=  - \log f^\prime(\varTily) 
    \\
    \PS &=\left( f^\prime(\varTily)\right)^{-z} \left( \frac{\partial \vart}{\partial \varTily}\right)    = z\frac{f^{\prime\prime}(\varTily)}{f^\prime(\varTily)}\varTilt + \frac{\jjj^{\prime}(\varTily)}{\left( f^\prime(\varTily)\right)^{z}} \label{eq:parameters_flat_space}
\end{aligned}
\end{equation}
depending on two arbitrary functions $f(\varTily)$ and $\jjj(\varTily)$.

Now, we need to specify the quantities appearing on the right-hand side of the transformation laws \eqref{eq:originalTP} for the background configurations and symmetry transformations considered above. After somewhat long but straightforward calculations we obtain
\begin{equation}
\begin{aligned}
\nnn_\mu \HH_A^\mu&=\frac{a_{L}}{12}\frac{1}{f^{\prime 2}}\left\{f,\varTily\right\} - \delta^z_0 a_{\kappa}\frac{\jjj^{\prime \prime}}{f^{\prime 2}}
\\
&-\delta^z_1\frac{a_{M}}{12}\left[\frac{1}{ f^{\prime 2}}\left( \varTilt\frac{\dd}{\dd \varTily}\{f,\varTily\}  + \left[(f,\jjj),\varTily\right] \right)  -\frac{2}{f^{\prime 3}}\{f,\varTily\}\left(\varTilt f^{\prime\prime} +\jjj^\prime \right)\right]
\\
\nnn_\mu \NN^\mu_A &= 
\delta^z_{-1} a_R\log f^\prime(\varTily)   -\delta^z_0\left(\frac{a_{K}}{4}\frac{\jjj^\prime}{f^\prime}-a_{\kappa}\frac{f^{\prime\prime}}{f^{\prime 2}} \right) + \delta^z_1\frac{a_{M}}{12}\frac{1}{f^{\prime 2}}\{f,\varTily\}
\\
\hhh_\mu \HH_A^\mu&= 
\delta^z_{-1} a_R\log f^\prime(\varTily) -\delta^z_0\frac{a_{K}}{4}\frac{\jjj^\prime}{f^\prime} - \delta^z_1\frac{a_{M}}{12}\frac{1}{f^{\prime 2}}\{f,\varTily\} 
\\
\hhh_\mu \NN_A^\mu &=0 
\,. \label{eq:contracted_anomalous_currents_flat}
\end{aligned}
\end{equation}
Here we used standard notations 
\begin{equation}
\begin{aligned}
    \{f,\varTily\} &= \frac{f^{\prime\prime\prime}}{f^\prime}-\frac{3}{2}\left(\frac{f^{\prime\prime}}{f^\prime}\right)^2
    \\
    \left[(f,\jjj),\varTily\right]&=\frac{3\left(f^{\prime \prime}\right)^2-f^{\prime} f^{\prime \prime \prime} \jjj^{\prime}-3 f^{\prime} f^{\prime \prime} \jjj^{\prime \prime}+\left(f^{\prime}\right)^2 \jjj^{\prime \prime \prime}}{\left(f^{\prime}\right)^3}\,.
\end{aligned}
\end{equation}
for the Schwarzian derivative (first line) and the BMS Schwarzian derivative \cite{Hao:2021urq} (second line), see also \cite{Barnich:2012rz,Barnich:2014kra,Oblak:2016eij} and Refs.~therein. 

The transformations \eqref{eq:originalTP} become
\begin{equation}
\begin{aligned}
 \hatTa^\star(\varTily) &=f^{\prime 2}\left(\Ta^\star( \vary)+z \jjj \Tb^\prime(\vary)\right)+\left(1+ z\right)f^\prime \jjj^{\prime}\Tb(\vary)  +\frac{a_{L}}{12}\left\{f,\varTily\right\}  
 \\
 &+\delta^z_{-1} a_{R} f^\prime \jjj^{\prime}   -\delta^z_0 \left[a_{\kappa}\left(\jjj^{\prime \prime} -  \frac{f^{\prime\prime}}{f^{\prime}}\jjj^{\prime} \right) + \frac{a_{K}}{4} \jjj^{\prime 2} \right] +\delta^z_1\frac{a_{M}}{12} [(f,\jjj),\varTily]   
  \\
\hatTb(\varTily) &= \left(f^\prime\right)^{1+z}\Tb(\vary)+ 
\delta^z_{-1} a_R\log f^\prime(\varTily)  +\delta^z_0\left(a_{\kappa}\frac{f^{\prime\prime}}{f^{\prime}} - \frac{a_{K}}{2}\jjj^\prime\right) + \delta^z_1\frac{a_{M}}{12}\{f,\varTily\} \, . \label{eq:generic_TaTb_v2}
\end{aligned}
\end{equation}

\subsection{The case of a compactified spatial coordinate}\label{sec:compact}

If $\varTily \in S^1$ the function $f$ describing changes of this coordinate has to be quasiperiodic,  $f(\varTily+2\pi)=f(\varTily)+2\pi$. Note that the background fields $\hhh_\mu$ and $\nnn_\mu$ as well as the transformation parameters $\lambda$ and $\psi$ remain periodic. Thus, all calculations of the anomalies and anomalous transformations remain valid. However, the currents do not need to be periodic. To facilitate the comparison of \eqref{eq:generic_TaTb_v2} with corresponding generalized Schwarzians, one has to separate periodic parts in the components of energy-momentum tensor. We write,
\begin{equation}
    \Tb(\vary) = \Tb^\star(\vary)+ a_{0}\,\vary\qquad \qquad \hatTb(\varTily) = \hatTb^\star(\varTily)+ \widetilde{a}_{0}\,\varTily  \label{Tbaoao}
\end{equation}
where $\Tb^\star$ and $\hatTb^\star$ are periodic functions, while $a_0$ and $\widetilde{a}_0$ are constants describing so called zero modes. 

One can write expressions similar to \eqref{Tbaoao} for  $\Ta^\star$ and $\hatTa^\star$ also. However, as we will see at the end of this subsection, the corresponding zero modes vanish. The same holds for the zero modes of $\Tb$ when $z\neq -1$, the only exception being the case $z=-1$ where $\Tb$ has vanishing conformal weight.

Let us take $z=-1$. Equation \eqref{eq:generic_TaTb_v2} yields
\begin{equation}   \hatTb^\star(\varTily)=\Tb^\star(\vary)+a_R \log f^\prime(\varTily)+ a_0 f(\varTily)-\widetilde{a}_0\varTily\,. 
\end{equation}
The periodicity condition for $\Tb^\star$ and $\hatTb^\star$,
\begin{eqnarray}
    \hatTb^\star(\varTily)
    &=&\hatTb^\star(\varTily+2\pi) \nonumber
    \\
    &=&\Tb^\star(\vary+2\pi)+a_R \log f^\prime(\varTily+2\pi)+ a_0 f(\varTily+2\pi)-\widetilde{a}_0(\varTily+2\pi)
    \nonumber
    \\
    &=&\Tb^\star(\vary)+a_R \log f^\prime(\varTily)+ a_0 f(\varTily)-\widetilde{a}_0\varTily+2\pi(a_0-\widetilde{a}_0) \nonumber
    \\
    &=&\hatTb^\star(\varTily) +2\pi(a_0-\widetilde{a}_0)
\end{eqnarray}
implies
\begin{equation}
    \widetilde{a}_0=a_0\,.
\end{equation}
This gives us the transformation rules of $\Ta^\star, \Tb^\star$ with a compactified spatial coordinate for $z=-1$
\begin{equation}
\begin{aligned}
\hatTa^\star(\varTily)
&=f^{\prime 2} \left(\Ta^{\star}(\vary)- \jjj \left(\Tb^{\star\prime}(\vary)+a_0\right)\right) +\frac{a_L}{12} \{f,\varTily\} + a_R f^{\prime} \jjj^{\prime}   
\\
\hatTb^\star(\varTily)&=\Tb^\star(\vary)+a_R \log f^\prime(\varTily)+ a_0 \left(f(\varTily)-\varTily\right)\,. \label{eq:bms2_TaTb_v3}
\end{aligned}
\end{equation}

For $z\neq-1$, Eq.~\eqref{eq:generic_TaTb_v2} yields
\begin{equation}
    \hatTb(\varTily) =  \left(f^\prime\right)^{1+z}\Tb(\vary) + p_z(\varTily)
\end{equation}
with some periodic function $p_z(\varTily)$. After separation of zero modes, this equation reads
\begin{equation}
    \hatTb^\star(\varTily) =  \left(f^\prime\right)^{1+z}\Tb^\star(\vary) + p_z(\varTily) + a_0 f \left(f^\prime\right)^{1+z} -\widetilde{a}_0\varTily
\end{equation}
so that the periodicity conditions require
\begin{equation}    \hatTb^\star(\varTily)=\hatTb^\star(\varTily) + 2\pi \left(a_0  \left(f^\prime(\varTily)\right)^{1+z} -\widetilde{a}_0\right)
\end{equation}
which can be satisfied for arbitrary $f$ iff $\widetilde{a}_0=a_0=0$.

One can easily repeat these arguments for $\Ta^\star$. The corresponding zero modes vanish since the conformal weight of $\Ta^\star$ is always equal to 2.

\subsection[Special values: \texorpdfstring{$z=1,0,-1$}{z=1,0,-1}]{Special values: \texorpdfstring{$\boldsymbol{z=1,0,-1}$}{z=1,0,-1}}\label{sec:SchzSpecial}

For $z=1$, a generalized Schwarzian which integrates the algebra \eqref{eq:bms3_algebra} to finite group transformations can be found in
\cite{Bagchi:2025vri}:
\begin{equation}
\begin{aligned}
\widetilde{T}_1^\star(\varTily)  & =f^{\prime 2}\left( T_1^\star(\vary)  + \jjj T_2^{\prime}(\vary) \right) +2 f^\prime \jjj^{\prime} T_2(\vary) + \frac{c_L}{12}\{f,\varTily\} +\frac{c_M}{12}\left[ (f, \jjj), \varTily \right]  
\\
\widetilde{T}_2(\varTily)  & =  f^{\prime 2} T_2(\vary) + \frac{c_M}{12}\{f,\varTily\} \,. \label{eq:central_charges_schwarzian_bms3_T1T2}
\end{aligned}
\end{equation}
By comparing these expressions with \eqref{eq:generic_TaTb_v2} we conclude that
\begin{equation}
    c_L=a_L\qquad \qquad c_M=a_M\,.\label{eq:cLaLcMaM}
\end{equation}

For $z=0$, by carefully matching the notations and conventions of  \cite{Afshar:2019tvp} with ours, one gets a generalized Schwarzian corresponding to finite transformations generated by the algebra  \eqref{eq:wcft2_algebra}  
\begin{equation}
\begin{aligned}
\hatTa(\varTily) 
& = f^{\prime 2}\Ta(\vary)+ f^\prime \jjj^\prime \Tb(\vary)  +\frac{c_L}{12}\left\{f,\varTily\right\}  -c_{\kappa}\left( \jjj^{\prime \prime} -\frac{f^{\prime\prime}}{f^{\prime}} \jjj^\prime\right) -\frac{c_{K}}{4}\jjj^{\prime 2} 
\\
\hatTb(\varTily) & = f^\prime \Tb(\vary) + c_{\kappa} \frac{f^{\prime\prime}}{f^{\prime}} -\frac{c_{K}}{2} \jjj^\prime \,.  \label{eq:central_charges_schwarzian_wcft_TaTb}
\end{aligned}
\end{equation}
which yields
\begin{equation}
c_{L} = a_L \qquad\qquad c_{\kappa} = a_{\kappa}\qquad \qquad
c_{K} = a_{K}\,.
\end{equation}

The group transformation rules corresponding to BMS$_2$ algebra \eqref{eq:bms2_algebra}, $z=-1$, can be found in \cite{Afshar:2021qvi}. In our notations, they read
\begin{equation}
\begin{aligned}
\hatTa^\star(\varTily)
&=f^{\prime 2} \left(\Ta^\star(\vary)- \jjj \left(\Tb^{\star \prime}(\vary)+c_0\right)\right) +\frac{c_L}{12} \{f,\varTily\} + c_R f^{\prime} \jjj^\prime 
\\
\hatTb^\star(\varTily)&=\Tb^\star(\vary)+c_R \log f^\prime(\varTily) + c_0\left(f(\varTily)-\varTily\right)\,.\label{eq:central_charges_schwarzian_bms2_TaTb}
\end{aligned}
\end{equation}
By comparing these equations with  \eqref{eq:bms2_TaTb_v3}, we see that two central charges coincide with the anomaly coefficients
\begin{equation}
    c_{L} = a_L\qquad \qquad c_R= a_R
\end{equation}
while the third one is given by a zero mode, $c_0=a_0$, which is present in the case of a compactified spatial dimension.

\subsection[Generic values: \texorpdfstring{$z\notin\{-1,0,1\}$}{z not -1,0,1}]{Generic values: \texorpdfstring{$\boldsymbol{z\notin\{-1,0,1\}}$}{z not in -1,0,1}}\label{sec:Schgeneric}

To the best of our knowledge, the finite transformations of the energy-momentum tensor (generalized Schwarzian) for generic $z \notin \{-1,0,1\}$ are not available in the literature.  Thus we use a different method to show matching of the central charges for generic $z$. Our construction is inspired by  \cite{Hao:2021urq}. 

Let us extend the variable $\vary$ to the complex plane and define the generators
\begin{equation}
    L_n = \frac{1}{2\pi i}\oint \vary^{n+1} \Ta^\star(\vary) \dd\vary  
    \qquad\qquad
    M_n = \frac{1}{2\pi i}\oint \vary^{n} \Tb(\vary)\dd\vary \,. \label{allzgenerators}
\end{equation}
where the integration runs over a circle around $\vary=0$. This integral representation was used in \cite{Hao:2021urq} for $z=1$ and in \cite{Despontin:2025dog_new} for $z=0$. We will demonstrate that the generators \eqref{allzgenerators} indeed provide a representation of the centrally extended algebra \eqref{eq:anyz_algebra} if and only if $c_L = a_L$.  

Consider anomalous symmetry transformations with the parameters $\lambda = -\varepsilon^\prime(\vary)$, and $ \psi = \eta^\prime(\vary)+z \vart \varepsilon^{\prime \prime}(\vary)$. They correspond to the vector field $\xi^\mu \partial_\mu = \varepsilon(\vary)\partial_\vary + \left(\eta(\vary)+z \vart \varepsilon^\prime(\vary) \right)\partial_\vart$. Thus, they are generated by a charge
\begin{eqnarray}
    Q(\chi) &=& \frac{1}{2\pi i} \oint  \big( \varepsilon(\vary) \Ta(\vart, \vary) +\left( \eta(\vary) + z \varepsilon^\prime(\vary) \vart \right)\Tb(\vary)\big)\dd\vary\, \nonumber
    \\
    &=& \frac{1}{2\pi i} \oint  \big(    \varepsilon(\vary) \Ta^\star(\vary)  +\eta(\vary) \Tb(\vary)
     \big)\dd \vary
\end{eqnarray}
which acts on a function $O$ of background fields as
\begin{eqnarray}
    [Q(\chi), O(\vart, \vary)]=  \delta_{\chi}O(\vart, \vary)\,.
\end{eqnarray}
with $\chi$ defined by the form of $\varepsilon$ and $\eta$ given above. To reproduce $L_n$ and $M_n$ one has to take $(\varepsilon,\eta)=(\vary^{n+1},0)\equiv\chi(L_n)$ and $(\varepsilon,\eta)=(0,\vary^{n})\equiv\chi(M_n)$, respectively. This allows us to represent the desired commutators as
\begin{equation}
\begin{aligned}
    [L_n, L_m] &= \frac{1}{2\pi i}\,\oint \vary^{m+1} \left(\delta_{\chi(L_n)}\Ta^\star(\vary)\right) \dd\vary
    \\
    [L_n, M_m] &= \frac{1}{2\pi i}\oint \vary^m \left(\delta_{\chi(L_n)}\Tb(\vary)\right) \dd\vary
        \\
    [M_n, M_m] &= \frac{1}{2\pi i}\oint \vary^m \left(\delta_{\chi(M_n)}\Tb(\vary)\right) \dd\vary \label{eq:commutator_formula}
\end{aligned}
\end{equation}

Here we have to use linearized versions of the transformations which can be read off from Eq.~\eqref{eq:generic_TaTb_v2}. For generic values of $z\notin\{ -1,0,1\}$,
\begin{equation}
\begin{aligned}
\delta_{\chi}\Ta^\star(\vary)  &=\varepsilon(\vary)\Ta^{\star \prime}(\vary) +2\varepsilon^\prime(\vary)\Ta^\star(\vary)  + (1+z)\eta^\prime(\vary)\Tb(\vary)  +z \eta(\vary)\Tb^{\prime}(\vary) +\frac{a_{L}}{12} \varepsilon^{\prime\prime\prime}(\vary) 
  \\
\delta_{\chi}\Tb(\vary) &= \varepsilon(\vary)\Tb^{\prime}(\vary) +(1+z)\varepsilon^{\prime}(\vary)\Tb(\vary) \,.
\end{aligned}
\end{equation}
Therefore, 
\begin{equation}
\begin{aligned}
\delta_{\chi(L_n)}\Ta^\star(\vary)  &=\vary^{n+1}\Ta^{\star \prime}(\vary) +2(n+1)\vary^{n}\Ta^{\star}(\vary)  +\frac{a_{L}}{12} n(n^2-1)\vary^{n-2}
  \\
\delta_{\chi(L_n)}\Tb(\vary) &= \vary^{n+1}\Tb^{ \prime}(\vary) +(1+z)(n+1)\vary^{n}\Tb(\vary) 
  \\
\delta_{\chi(M_n)}\Tb(\vary) &= 0\,.
\end{aligned}
\end{equation}
After substituting these relations in the commutators \eqref{eq:commutator_formula}, simplifying the expressions, and using again the definitions of generators $L_n$ and $M_n$ in terms of $\Ta^\star$ and $\Tb$, one obtains an algebra
\begin{equation}
\begin{aligned}
  [L_n, L_m] &=  (n-m)\,L_{n+m}   + \frac{a_{L}}{12}\, n(n^2-1)\,\delta_{n+m,0}
   \\
    [L_n, M_m] &=\left(z(n+1)-m\right) M_{n+m}
    \\
    [M_n, M_m] &=0 \label{algebragenericz}
\end{aligned}    
\end{equation}
which reproduces \eqref{eq:anyz_algebra} if
\begin{equation}
    c_L=a_L\,. \label{cLaLgeneric}
\end{equation}

As a byproduct, we also obtain a generalized Schwarzian for the algebra \eqref{eq:anyz_algebra} with $z\notin\{ -1,0,1\}$:
\begin{equation}
\begin{aligned}
 \hatTa^\star(\varTily) &=f^{\prime 2}\left(\Ta^\star( \vary)+z \jjj \Tb^\prime(\vary)\right)+\left(1+ z\right)f^\prime \jjj^{\prime}\Tb(\vary)  +\frac{c_{L}}{12}\,\left\{f,\varTily\right\}   
  \\
\hatTb(\varTily) &= \left(f^\prime\right)^{1+z}\Tb(\vary) \, . \label{eq:z_TaTb_v2}
\end{aligned}
\end{equation}


\section{Conclusions}\label{sec:conclu}

In this paper we classified Weyl and boost anomalies of two-dimensional conformal Carroll theories for arbitrary anisotropy exponent $z$ by solving the Wess--Zumino consistency conditions up to mass dimension two. The result depends sharply on $z$. For generic $z$ there is a single mixed Weyl-boost anomaly, $\mathcal{A}_L$, whose coefficient is the Virasoro central charge, $c_L=a_L$. Additional anomalies arise precisely for the three values of $z$ at which the conformal Carroll algebra admits additional central extensions:
\begin{itemize}
\item $z=1$ (BMS$_3$): a second mixed anomaly, $\mathcal{A}_M$, with $c_M=a_M$
\item $z=0$ (twisted warped Virasoro): the anomaly $\mathcal{A}_K$ found by Jensen~\cite{Jensen:2017tnb}, with $c_K=a_K$, and a mixed anomaly $\mathcal{A}_\kappa$ not considered previously, whose coefficient is the twist central charge, $c_\kappa=a_\kappa$
\item $z=-1$ (BMS$_2$): a pure Weyl anomaly, $\mathcal{A}_R$, with $c_R=a_R$.
\end{itemize}
We established these identifications by integrating the anomalies to anomalous actions, deriving the anomalous Ward identities and currents, and comparing the resulting finite transformations of the energy-momentum tensor with the generalized Schwarzians of the corresponding algebras. For generic $z$, where no generalized Schwarzian was available, we instead reconstructed the centrally extended algebra from the anomalous transformations of the modes and, as a byproduct, obtained the generalized Schwarzian \eqref{eq:z_TaTb_v2} for all $z$.

Thus every central charge of the conformal Carroll algebras has an anomaly counterpart, with one exception: the central charge $c_0$ of BMS$_2$. It does not correspond to an anomaly but arises from a zero mode of the energy-momentum tensor when the spatial coordinate is compact. This makes precise in which sense central charges of conformal Carroll algebras are anomalies, and in which sense they can have a different origin.

Several questions remain open. First, we restricted to mass dimension at most two. The match with the classification of central extensions suggests that no further non-trivial Weyl or boost anomalies exist; for $z=1$ this is supported by the Weyl-weight argument of Ref.~\cite{Delfante:2026qxe}, but a proof for generic $z$ is lacking. Second, the status of the two diffeomorphism anomaly candidates in Appendix~\ref{sec:diffan} is unresolved: we could neither prove nor disprove their non-triviality, and it would be interesting to settle whether they are genuinely new or cohomologous to the Weyl-boost anomalies.

Our results apply both to anomalies generated by quantization and to classical anomalies of holographic setups, where the central charges are fixed by the bulk theory. For instance, three-dimensional flat space Einstein gravity yields $c_M=3/G$ and $c_L=0$~\cite{Barnich:2006av}, so $a_M=3/G$ and $a_L=0$; flat space chiral gravity switches on $a_L$~\cite{Bagchi:2012yk}; near-horizon~\cite{Afshar:2015wjm} and flat space SYK/JT~\cite{Afshar:2019axx} setups realize the $z=0$ anomalies; and flat JT gravity~\cite{Afshar:2021qvi} realizes the $z=-1$ case. Conversely, any microscopic Carrollian field theory must reproduce some combination of our anomalies, which provides a non-trivial check of loop computations in such theories~\cite{Cotler:2024xhb}. Relatedly, when the Carrollian conformal symmetries are gauged, as for null strings \cite{Isberg:1993av,Bagchi:2013bga,Bagchi:2015nca,Bagchi:2021rfw, Sheikh-Jabbari:2026vqh}, the anomaly coefficients must cancel against the ghost contributions, as in the BRST quantization of BMS-like field theories~\cite{Figueroa-OFarrill:2024wgs,Batlle:2024ahz}. 

We conclude with some directions for future research.
\begin{itemize}
\item \emph{Vacuum polarization and Hawking flux.} The four Ward identities \eqref{eq:ward_id} restrict all four components of the energy-momentum tensor, so on suitable backgrounds they should determine it up to two integration functions. This should allow computing the Hawking flux of black holes in anomalous Carrollian theories, analogous to the Lorentzian analysis of Christensen and Fulling~\cite{Christensen:1977jc}, and generalizing the Carrollian limit of the flux considered in Ref.~\cite{Aggarwal:2024yxy}.
\item \emph{Fermions.} It could be rewarding to include chiral and parity anomalies of fermionic Carrollian theories, with possible applications to Carrollian analogues of Hall-type effects.
\item \emph{Carrollian limits.} A potentially interesting alternative to intrinsically Carrollian calculations is to extract the anomaly coefficients from the Carrollian limit of Lorentzian quantum field theories on suitable backgrounds \cite{Vassilevich:2024vei}, and to compare them with direct computations in explicit Carrollian models \cite{Copetti:2019ooe,Hao:2021urq,Hao:2022xhq,Cotler:2024xhb,Chen:2024voz,Aggarwal:2025hji,Yu:2022bcp_new}.
\item \emph{Higher dimensions.} Finally, it would be gratifying to extend the classification to three-dimensional Carrollian theories building on the BRST analysis in \cite{Baulieu:2025itt}, relevant for four-dimensional flat space holography \cite{Donnay:2022aba,Bagchi:2022emh,Hartong:2025jpp,Hartong:2026rbr}. Also, the planar Carroll group $(z=1)$ admits a two-parameter exotic central extension which implies a Hall-type behavior \cite{Zeng:2024bcl}; whether it has anomaly counterparts remains open.
\end{itemize}


\paragraph{Note added.} After this work was completed, Ref.~\cite{Delfante:2026qxe} appeared, which classifies Weyl and Carroll boost anomalies of Carrollian CFTs in 2D for $z=1$ using local BRST cohomology, and matches them holographically to three-dimensional asymptotically flat Einstein gravity. In their setup the Weyl and boost connections are treated as independent background fields (subject to torsion constraints; see \cite{Fiorucci:2026nyg} for the underlying gauging of the conformal Carroll algebra), whereas in our approach all background data are constructed from the Carrollian structure $(h_\mu,\,n_\mu)$. Once the connections are expressed through the latter, their mixed Weyl--Carroll anomaly reduces to our $\mathcal{A}_M$ in \eqref{eq:Wc2prime} and their pure Weyl anomaly to the Weyl part of our $\mathcal{A}_L$ in \eqref{eq:deltaW1}, which in our setup requires a boost completion. Their third class, a pure Carroll boost anomaly, relies on an independent boost connection and has no counterpart here; consistently, it does not induce a central extension. In particular, their relation between the mixed anomaly coefficient and $c_M$ agrees with ours. For $z=1$, their completeness argument also supports our expectation that no further anomalies arise beyond mass dimension two.


\acknowledgments
We thank Hamid Afshar, Ankit Aggarwal, Arjun Bagchi, Sergio Barbosa, Florian Ecker, Sylvain Fichet, Stefan Fredenhagen, Kristan Jensen, Luciano Montecchio, Gerben Oling, Simon Pekar, Stefan Prohazka, Jakob Salzer, and Matthieu Vilatte for discussions. LS and DV are grateful to DG for warm hospitality at TUW where most of this work has been done. DG was supported by the Austrian Science Fund (FWF) [Grants DOI: \href{https://www.fwf.ac.at/en/research-radar/10.55776/P33789}{10.55776/P33789}, \href{https://www.fwf.ac.at/en/research-radar/10.55776/P36619}{10.55776/P36619}, \href{https://www.fwf.ac.at/en/research-radar/10.55776/PAT1871425}{10.55776/PAT1871425}]. LS was supported by the S\~ao Paulo Research Foundation (FAPESP) through the grants 2023/11293-0 and 2025/27243-8. DV was supported by the S\~ao Paulo Research Foundation (FAPESP) through the grant 2021/10128-0.

\paragraph{AI use disclosure.} The authors used the free version of \texttt{ChatGPT} (OpenAI) to assist with manuscript editing and a TU Wien subscription of \texttt{Claude} (Anthropic) as an adversarial referee and to cross check references. All calculations were performed by the authors.


\appendix

\section{Symmetry transformations of some fields}\label{sec:appA}

Here we present symmetry transformations of some composite fields
\begin{equation}
\begin{aligned}
\delta_{\chi}\sqrtgamma &=\partial_\mu\left(\sqrtgamma  \,\xi^\mu \right)+ \left(1+z\right)\lambda \sqrtgamma 
 \\
    \delta_\chi \Gamma^{\mu}_{~\nu \rho} &=  \mathcal{L}_\xi\Gamma^{\mu}_{~\nu\rho} + \partial_\rho \partial_\nu \xi^\mu +  \left( \www^\mu \hhh_\nu +  z\vvv^\mu\nnn_\nu \right) \partial_\rho\lambda - \vvv^\mu \hhh_\nu \partial_\rho\psi
\\
    \delta_\chi \varepsilon^{\mu \nu} &= \mathcal{L}_\xi \varepsilon^{\mu \nu} - \lambda \left(1+z\right)\varepsilon^{\mu \nu}
\\
    \delta_\chi \HHH &=  \mathcal{L}_\xi \HHH - z\lambda \HHH - \dotderiv{\lambda}
    \\
    \delta_\chi \NNN &=  \mathcal{L}_\xi \NNN - \lambda \NNN - \psi \HHH + \dotderiv{\psi} + z\primederiv{\lambda}
\end{aligned}
\end{equation}
their derivatives
\begin{equation}
\begin{aligned}
    \delta_{\chi} \primederiv{H} &=
    \mathcal{L}_{\xi} \primederiv{\HHH} + \psi \dotderiv{\HHH} - (1+z)\lambda \primederiv{\HHH}  -z \primederiv{\lambda} \HHH - \primederiv{(\dotderiv{\lambda})}
    \\
    \delta_{\chi} \dotderiv{\HHH} &=
    \mathcal{L}_{\xi} \dotderiv{\HHH}  - 2z \lambda \dotderiv{\HHH} - z \dotderiv{\lambda} \HHH - \ddotderiv{\lambda} 
    \\
    \delta_{\chi} \primederiv{\NNN} 
    &= \mathcal{L}_{\xi} \primederiv{\NNN} + \psi \dotderiv{\NNN} - 2\lambda \primederiv{\NNN}  - \psi \primederiv{\HHH} - \primederiv{\lambda}\NNN - \primederiv{\psi}\HHH +\primederiv{(\dotderiv{\psi})} + z \pprimederiv{\lambda} 
    \\
    \delta_{\chi} \dotderiv{\NNN} 
    &= \mathcal{L}_{\xi} \dotderiv{\NNN} - (1+z) \lambda \dotderiv{\NNN} - \dotderiv{\lambda}\NNN - \psi \dotderiv{\HHH}  - \dotderiv{\psi}\HHH + \ddotderiv{\psi}+z\dotderiv{(\primederiv{\lambda})} 
    \end{aligned}
\end{equation}
and variations of the derivatives of transformation parameters
\begin{equation}
\begin{aligned}
    \delta_{\chi_1}\dotderiv{\lambda}_2 &= \mathcal{L}_{\xi_1}(\dotderiv{\lambda}_2) - \dotderiv{\left(\mathcal{L}_{\xi_2}\lambda_1 \right)}- z\lambda_1 \dotderiv{\lambda}_2 
    \\
    \delta_{\chi_1}\primederiv{\lambda}_2 &= \mathcal{L}_{\xi_1}(\primederiv{\lambda}_2) - \primederiv{\left(\mathcal{L}_{\xi_2}\lambda_1 \right)}+\psi_1\dotderiv{\lambda}_2 - \lambda_1\primederiv{\lambda}_2 
    \\
    \delta_{\chi_1}\dotderiv{\psi}_2 &=\mathcal{L}_{\xi_1}(\dotderiv{\psi}_2) -\dotderiv{\left(\mathcal{L}_{\xi_2}\psi_1 \right)} -z\dotderiv{\psi}_2\lambda_1+\left(1-z\right)\left( \dotderiv{(\psi_1\lambda_2)}-\dotderiv{(\psi_2\lambda_1)} \right) 
     \\
    \delta_{\chi_1}\primederiv{\psi}_2 &= 
    \mathcal{L}_{\xi_1}(\primederiv{\psi}_2) - \primederiv{\left(\mathcal{L}_{\xi_2}\psi_1 \right)} +\psi_1\dotderiv{\psi}_2 - \primederiv{\psi}_2\lambda_1  + \left(1-z \right)\left( \primederiv{(\psi_1\lambda_2)}-\primederiv{(\psi_2\lambda_1)} \right) \,.
\end{aligned}
\end{equation}

Here are finite symmetry transformations of composite fields used in Section \ref{sec:actions}:
\begin{equation}
\begin{aligned}
\sqrt{\widetilde{\gamma}}&= \sqrtgamma  e^{\lambda \left(1+z\right)}\qquad \qquad \tilde{\varepsilon}^{\mu\nu}=\varepsilon^{\mu\nu} e^{-\lambda\left(1+z\right)}
\\
\widetilde{\HHH}&=e^{-z \lambda}\big(\HHH-\dotderiv{\lambda}\big)
\\
\widetilde{\NNN}&=e^{-\lambda}\big(\NNN+z\primederiv{\lambda}\big) - \psi e^{-z \lambda}\big(\HHH-\dotderiv{\lambda}\big) + e^{-z \lambda}\dotderiv{\psi} 
\\
\widetilde{\GA}^\mu_{~\nu\rho}&=(\jac^{-1})^\mu_{~\alpha}\jac^\sigma_{~\nu}\jac^\beta_{~\rho}\GA^\alpha_{~\sigma\beta}+ (\jac^{-1})^\mu_{~\beta}\partial_\nu \jac^\beta_{~\rho}  \\
&+(\jac^{-1})^\mu_{~\alpha}\jac^\sigma_{~\nu}\jac^\beta_{~\rho}\left[\left(\www^\alpha \hhh_\beta + z\vvv^\alpha\nnn_\beta \right)\partial_\sigma\lambda - e^{\lambda\left(1-z\right)}\vvv^\alpha \hhh_\beta \partial_\sigma\psi\right] 
\label{eq:NandNH_transformation}
\end{aligned}
\end{equation}

\section{Details of calculations of Weyl and boost anomalies}\label{sec:appBoostWeylAnoma}

In the analysis of boost and Weyl anomalies the diffeomorphism invariance plays a crucial role considerably reducing the number of structures which are allowed in anomalies and counterterms.

\paragraph{Mass dimension 0.}
The most general boost-Weyl anomaly of mass dimension 0 reads
\begin{eqnarray}
    \mathcal{A}^{(0)}(\chi)=\mathcal{A}^{(0)}_{1}(\chi) + \mathcal{A}^{(0)}_{2}(\chi) 
    \label{eq:0anomaly}
\end{eqnarray}
with
\begin{eqnarray}
    \mathcal{A}^{(0)}_{1}(\chi)=\alp_1\int{\dd^2 \varx \sqrtgamma \, \lambda  }\qquad \qquad \mathcal{A}^{(0)}_{2}(\chi) =  \alp_2\int{\dd^2 \varx \sqrtgamma \, \psi }   
\end{eqnarray}
where $\alp_1, \alp_2$ are arbitrary constants. Trivial anomalies can be generated by a single term,
\begin{equation}
    \mathcal{A}^{(0)}_{\mathrm{triv}}(\chi)=\delta_{\chi}\left(\bet\int{\dd^2 \varx \sqrtgamma } \right) =  (1+z)\bet\int{\dd^2 \varx \sqrtgamma \,\lambda } \,.
\end{equation}
This is the triviality statement obtained already in Section \ref{sec:anomz-1}. The WZ conditions for these anomalies are discussed in Sections \ref{sec:anomz-1} and \ref{sec:anomaz0}.
\paragraph{Mass dimension 1.}
The most general boost-Weyl anomaly of mass dimension 1 takes the form
\begin{eqnarray}
    \mathcal{A}^{(1)}(\chi)=\sum_{\ell=1}^{4}\mathcal{A}^{(1)}_{\ell}(\chi) 
    \label{eq:1anomaly}
\end{eqnarray}
where
\begin{equation}
\begin{aligned}
    \mathcal{A}^{(1)}_{1}(\chi)&=\alp_1\int{\dd^2 \varx \sqrtgamma \, \lambda \HHH  } \qquad\qquad \mathcal{A}^{(1)}_{2}(\chi)&=\alp_2\int{\dd^2 \varx \sqrtgamma \, \lambda \NNN  } 
    \\
    \mathcal{A}^{(1)}_{3}(\chi) &=  \alp_3\int{\dd^2 \varx \sqrtgamma \, \psi \HHH}  \qquad\qquad \mathcal{A}^{(1)}_{4}(\chi)&=\alp_4\int{\dd^2 \varx \sqrtgamma \, \psi \NNN  }  
\end{aligned}
\end{equation}
Possible terms with derivatives of the transformation parameters are not independent due to \eqref{integrationbyparts}. 

The most general trivial solution of WZ-conditions with mass dimension 1 takes the form
\begin{eqnarray}
    \mathcal{A}^{(1)}_{\mathrm{triv}}(\chi)&=&\delta_{\chi}\left(\int{\dd^2 \varx \sqrtgamma \left(\bet_1 \HHH + \bet_2 \NNN\right) } \right) \nonumber 
    \\
    &=& \int{\dd^2 \varx \sqrtgamma \big[\left(-\mathcal{L}_{\xi} + (1+z)\lambda\right)\left(\bet_1 \HHH + \bet_2 \NNN\right) } \nonumber
    \\
    &&+\bet_1 \big(\mathcal{L}_\xi \HHH - z\lambda \HHH - \dotderiv{\lambda} \big) \nonumber
    \\
    && +\bet_2 \big(  \mathcal{L}_\xi \NNN - \lambda \NNN - \psi \HHH + \dotderiv{\psi} + z\primederiv{\lambda} \big)\big]\nonumber
    \\
    &=& \int{\dd^2x \sqrtgamma \big( \bet_1 \lambda \HHH + z \bet_2 \lambda \NNN -\bet_2 \psi \HHH} \nonumber
    \\
    &&-\bet_1 \dotderiv{\lambda} +z \bet_2  \primederiv{\lambda}+\bet_2 \dotderiv{\psi} \big)
\end{eqnarray}
which vanishes up to boundary
terms due to \eqref{integrationbyparts}. Thus, any solution of the WZ conditions of mass dimension 1 is non-trivial.

\paragraph{Mass dimension 2.}
The most general boost-Weyl anomaly of mass dimension 2 is
\begin{eqnarray}
    \mathcal{A}^{(2)}(\chi)=\sum_{\ell=1}^{14}\mathcal{A}^{(2)}_{\ell}(\chi) 
    \label{eq:2anomaly}
\end{eqnarray}
where
\begin{equation}
\begin{aligned}
    \mathcal{A}^{(2)}_{1}(\chi)&=\alp_1\int{\dd^2 \varx \sqrtgamma \, \lambda \HHH^2  } & \mathcal{A}^{(2)}_{2}(\chi)&=\alp_2\int{\dd^2 \varx \sqrtgamma \, \lambda \NNN^2  } 
    \\
    \mathcal{A}^{(2)}_{3}(\chi) &=  \alp_3\int{\dd^2 \varx \sqrtgamma \, \psi \HHH^2} \qquad\qquad & \mathcal{A}^{(2)}_{4}(\chi)&=\alp_4\int{\dd^2 \varx \sqrtgamma \, \psi \NNN^2  }  
    \\
    \mathcal{A}^{(2)}_{5}(\chi)&=\alp_5\int{\dd^2 \varx \sqrtgamma \, \lambda \HHH \NNN  } & \mathcal{A}^{(2)}_{6}(\chi)&=\alp_6\int{\dd^2 \varx \sqrtgamma \, \psi \HHH\NNN  } 
    \\
    \mathcal{A}^{(2)}_{7}(\chi)&=\alp_7\int{\dd^2 \varx \sqrtgamma \, \lambda \dotderiv{\HHH}   } & \mathcal{A}^{(2)}_{8}(\chi)&=\alp_8\int{\dd^2 \varx \sqrtgamma \, \lambda \primederiv{\HHH} } 
    \\
    \mathcal{A}^{(2)}_{9}(\chi)&=\alp_9\int{\dd^2 \varx \sqrtgamma \, \psi \dotderiv{\HHH}   } & \mathcal{A}^{(2)}_{10}(\chi)&=\alp_{10}\int{\dd^2 \varx \sqrtgamma \, \psi \primederiv{\HHH} } 
    \\
    \mathcal{A}^{(2)}_{11}(\chi)&=\alp_{11}\int{\dd^2 \varx \sqrtgamma \, \lambda \dotderiv{\NNN}   } & \mathcal{A}^{(2)}_{12}(\chi)&=\alp_{12}\int{\dd^2 \varx \sqrtgamma \, \lambda \primederiv{\NNN} } 
    \\
    \mathcal{A}^{(2)}_{13}(\chi)&=\alp_{13}\int{\dd^2 \varx \sqrtgamma \, \psi \dotderiv{\NNN}   } & \mathcal{A}^{(2)}_{14}(\chi)&=\alp_{14}\int{\dd^2 \varx \sqrtgamma \, \psi \primederiv{\NNN} }\,.
    \end{aligned}
\end{equation}
There is a 3-parameter family of trivial anomalies,
\begin{eqnarray}
    \mathcal{A}^{(2)}_{\mathrm{triv}}(\chi)&=&\delta_{\chi}\left(\int{\dd^2 \varx \sqrtgamma \left(\bet_1 \HHH^2 + \bet_2 \NNN^2 + \bet_3 \HHH \NNN \right) } \right) \nonumber 
    \\ 
     &=&  \int{\dd^2 \varx \sqrtgamma \big(    (1-z)\bet_1  \lambda\HHH^2 - (1-z)\bet_2 \lambda\NNN^2  - 2\bet_2\psi \HHH\NNN - \bet_3 \psi \HHH^2}\nonumber 
    \\
    &&   - 2\bet_1\dotderiv{\lambda}\HHH - \bet_3\dotderiv{\lambda}\NNN         + 2\bet_2\dotderiv{\psi}\NNN + 2z\bet_2\primederiv{\lambda}\NNN  +  \bet_3\dotderiv{\psi}\HHH + z\bet_3\primederiv{\lambda}\HHH\big) 
\end{eqnarray}
By using \eqref{integrationbyparts} and neglecting boundary terms one obtains
\begin{eqnarray}
    \mathcal{A}^{(2)}_{\mathrm{triv}}(\chi)
    &=&  \int{\dd^2 \varx \sqrtgamma \big[    - \bet_1\big( (1+z)  \lambda\HHH^2 - 2\lambda \dotderiv{\HHH} \big)}\nonumber 
    \\
    &&  -\bet_2\big( (1+z) \lambda\NNN^2   + 2z\lambda\primederiv{\NNN} + 2\psi\dotderiv{\NNN} \big)       \nonumber
    \\
    &&  -\bet_3\big(  (1+z)\lambda\HHH \NNN  - \lambda\dotderiv{\NNN} + z\lambda\primederiv{\HHH} +  \psi\dotderiv{\HHH} \big)  \big]\,. \label{eq:trivial_dim_2}
\end{eqnarray}
We identify three independent trivial solutions of WZ conditions. 
We can use them to simplify the computations by decreasing the number of independent structures in \eqref{eq:2anomaly} to 11. We remove the structures $\mathcal{A}^{(2)}_{7}, \mathcal{A}^{(2)}_{11}, \mathcal{A}^{(2)}_{13}$ for every $z$. Variation of the remaining terms can be brought to the form
\begin{equation}
    \delta_{\chi_1}\mathcal{A}^{(2)}(\chi_2)=\mathcal{F}_1(\chi_1,\chi_2) + \mathcal{F}_2(\chi_1,\chi_2)
\end{equation}
where
\begin{eqnarray}
    \mathcal{F}_1(\chi_1,\chi_2) &=& \int{\dd^2 \varx \sqrtgamma \left[ \left(- \mathcal{L}_{\xi_2}\lambda_1  \right) \left( \alp_{1} \HHH^2 + \alp_{2} \NNN^2+\alp_{5} \HHH \NNN +\alp_{8} \primederiv{\HHH} + \alp_{12}\primederiv{\NNN}\right) \right.} \nonumber\nonumber
    \\
    &&+\left(  - \mathcal{L}_{\xi_2}\psi_1 - \left(1-z \right) \psi_2\lambda_1 \right) \big(\alp_{3} \HHH^2 + \alp_{4} \NNN^2 + \alp_{6} \HHH \NNN  + \alp_{9}\dotderiv{\HHH} +\alp_{10}\primederiv{\HHH} +\alp_{14}\primederiv{\NNN} \big) \nonumber
\end{eqnarray}
and
\begin{eqnarray}
    &&\mathcal{F}_2(\chi_1,\chi_2) = \int \dd^2 \varx \sqrtgamma \left[ (1-z)\big(\alp_1\HHH^2-\alp_2\NNN^2-\alp_{12}\primederiv{\NNN}\big)\lambda_1 \lambda_2 -z \alp_{12}\primederiv{\lambda}_1\primederiv{\lambda}_2
    \right.\\
    &&\qquad -\big(\alp_6 \HHH^2 + 2 \alp_4 \HHH \NNN -\alp_{10} \dotderiv{\HHH}+\alp_{14}(\primederiv{\HHH}-\dotderiv{\NNN})  \big)\psi_1\psi_2 
    \nonumber
    \\
    &&\qquad-\alp_8\primederiv{\lambda}_2\dotderiv{\lambda}_1 -\alp_{12}\primederiv{\lambda}_2\dotderiv{\psi}_1+ \alp_{10}\primederiv{\psi}_2 \dotderiv{\lambda}_1\nonumber
    \\
    &&\qquad+\HHH^2\big((1-z)(\alp_3 + \alp_9) \lambda_1 \psi_2  + \left(  (1-z)(\alp_3+\alp_9) + \alp_8 - \alp_5  \right) \lambda_2 \psi_1 \big)\nonumber
    \\
    &&\qquad -(1-z)(\alp_4 - \alp_{14})\NNN^2\left(\lambda_1 \psi_2-\lambda_2 \psi_1\right) \nonumber 
    \\
    &&\qquad -\HHH \NNN \lambda_2 \psi_1\big(\alp_{10} + 2(\alp_2-\alp_{12}) -(1-z)\alp_6 \big)  
    +2(\alp_2-\alp_{12})\dotderiv{\psi}_1\lambda_2 \NNN -(1-z)\alp_{10}\primederiv{\psi}_1\lambda_2 \HHH   \nonumber
    \\
    &&\qquad -\left(2\alp_1\HHH +(\alp_5 -\alp_8)\NNN\right)\dotderiv{\lambda}_1 \lambda_2 + \left(z(\alp_5 - \alp_8)\HHH + (2z\alp_2 - (1+z)\alp_{12})\NNN \right)\primederiv{\lambda}_1\lambda_2 \nonumber
    \\
    &&\qquad +\alp_6 \HHH  \dotderiv{\psi}_1\psi_2 + (2\alp_4 - \alp_{14})\NNN  \dotderiv{\psi}_1\psi_2 - \alp_{14}\HHH\primederiv{\psi}_1\psi_2 \nonumber
    \\
    &&\qquad -\HHH\big(2(\alp_2+\alp_9) \dotderiv{\lambda}_1 \psi_2 +(\alp_8 + (1-z)\alp_9)\dotderiv{\lambda}_2\psi_1\big) 
    -\NNN\big( (\alp_6-\alp_{10})\dotderiv{\lambda}_1 \psi_2 +\alp_{12}\dotderiv{\lambda}_2\psi_1\big) \nonumber 
    \\
    &&\qquad +\HHH\big(z(\alp_6 - \alp_{10})\primederiv{\lambda}_1\psi_2 +(\alp_{12}-(1-z)\alp_{10})\primederiv{\lambda}_2\psi_1\big) \nonumber
    \\
    && \qquad + \NNN \left( 2z(\alp_4 - \alp_{14})\primederiv{\lambda}_1\psi_2  -(1-z)\alp_{14}\primederiv{\lambda}_2\psi_1 \right)\nonumber
    \\
    && \qquad +\HHH\big((\alp_5-\alp_8-(1-z)\alp_9)\dotderiv{\psi}_1\lambda_2-(1-z)\alp_9\dotderiv{\psi}_2\lambda_1\big)
     \left.-(1-z)\alp_{14} \left(\primederiv{\psi}_1\lambda_2-\primederiv{\psi}_2\lambda_1\right)\NNN \right]\,.\nonumber
\end{eqnarray}
(For a detailed calculation of symmetry variation of a particular term see Section \ref{sec:anomz1}.)
After antisymmetrization in $\chi_1,\chi_2$ the terms in $\mathcal{F}_1(\chi_1,\chi_2)$ reproduce the desired terms of $\mathcal{A}^{(2)}([\chi_1,\chi_2])$. Thus, $\mathcal{F}_2(\chi_1,\chi_2)-\mathcal{F}_2(\chi_2,\chi_1)$ should vanish. This yields a number of restrictions on the coefficients $\alp_\ell$ with the only solutions being the anomalies \eqref{eq:deltaW1} for all $z$ and \eqref{eq:Wc2prime} for $z=1$. 

\section{Diffeomorphism anomalies}\label{sec:diffan}

As a byproduct of our analysis we found two solutions of the WZ conditions that depend on the diffeomorphism parameter $\xi$. Both solutions exist for all values of $z$. The first one is given by the expression
\begin{equation}
    \mathcal{A}_G (\chi)= \frac{a_{G}}{192\pi}\int{\dd^2 \varx  \sqrtgamma \,\varepsilon^{\alpha \beta} \big[ -\xi^\nu \partial_\mu \partial_\alpha \Gamma^\mu_{~\nu \beta} +\psi \partial_\alpha\big(\Gamma^\mu_{~\nu \beta}\vvv^\nu \hhh_\mu \big) -  \lambda \partial_\alpha\big(\Gamma^\mu_{~\nu \beta}\left( \www^\nu \hhh_\mu +z\vvv^\nu\nnn_\mu\right)\big)\big]} \label{eq:deltaHatW2}
\end{equation}
For $z=0$, this anomaly was found in \cite{Jensen:2017tnb}. General proof of consistency of this anomaly is similar to that for $z=0$, so we omit details. The $\xi$ dependent term is similar to the usual gravitational anomaly in 2D \cite{Bardeen:1984pm}, just the Christoffel symbol is different. The second solution 
\begin{equation}
    \mathcal{A}_{D}(\chi) = \frac{a_{D}}{192\pi}\int{\dd^2 \varx  \sqrtgamma \,\varepsilon^{\alpha \beta} \,\big[- \xi^\mu \partial_\mu \partial_\alpha\GA^\nu_{~\nu \beta}  - (1+z) \lambda \partial_\alpha\GA^\nu_{~\nu \beta}\big]\,}  \label{eq:deltaHatW2_2}
\end{equation}
also exists for any $z$. Checking the WZ conditions for this case is straightforward. Despite our efforts, we were not able to either prove rigorously or disprove the non-triviality of these two anomaly candidates.  Nevertheless, we also present the corresponding anomalous action,
\begin{align}
    \mathcal{W}&=  \frac{a_{G}}{192\pi}\left[\mathfrak{N}_3(\jac) - \int{\big(\jac^{\mu}_{~\alpha}\widetilde{\GA}^\alpha_{~\beta}(\jac^{-1})^\beta_{~\nu} - \dd \jac^\mu_{~\rho}(\jac^{-1})^\rho_{~\nu}\big)\wedge\big( \GA^\nu_{~\mu} +\dd \jac^\nu_{~\rho}(\jac^{-1})^\rho_{~\mu}\big)}\right] \nonumber
    \\
    & - \frac{a_{D}}{192\pi} \int{\big(\jac^{\mu}_{~\alpha}\widetilde{\GA}^\alpha_{~\beta}(\jac^{-1})^\beta_{~\mu} - \dd \jac^\mu_{~\rho}(\jac^{-1})^\rho_{~\mu}\big)\wedge\big( \GA^\nu_{~\nu} +\dd \jac^\nu_{~\rho}(\jac^{-1})^\rho_{~\nu}\big)} \,.
\end{align}
Here
\begin{eqnarray}
    \widetilde{\GA}^\mu_{~\nu}&=&  (\jac^{-1})^\mu_{~\alpha}\GA^\alpha_{~\beta}\jac^\beta_{~\nu}+(\jac^{-1})^\mu_{~\alpha}\dd \jac^\alpha_{~\nu}\nonumber\\
 &&
 +(\jac^{-1})^\mu_{~\alpha}\big[\left(\www^\alpha \hhh_\beta + z\vvv^\alpha\nnn_\beta \right)\dd\lambda - e^{\lambda\left(1-z\right)}\vvv^\alpha \hhh_\beta \dd\psi\big]\jac^\beta_{~\nu}\,
\end{eqnarray}
We used a form notation $\GA^\mu_{~\nu}=\GA^\mu_{~\nu\rho}\dd x^\rho$.
Here $\mathfrak{N}_3(\jac)$ is the usual Wess--Zumino term for a gravitational anomaly. Let $\mathcal{U}$ be a 3D manifold such that our 2D Carrollian spacetime  $\mathcal{M}$ is its boundary. One smoothly extends the fields from $\mathcal{M}$ to $\mathcal{U}$. Then,
\begin{eqnarray}
    \mathfrak{N}_3(\jac) = \frac{1}{3}\int_{\mathcal{U}}{\operatorname{tr}\left(\dd \jac\,\jac^{-1}\right)^3}=\frac{1}{3}\int_{\mathcal{U}}{\dd \jac^\mu_{~\rho} (\jac^{-1})^\rho_{~\nu}\wedge \dd \jac^\nu_{~\alpha} (\jac^{-1})^\alpha_{~\s}\wedge \dd \jac^\s_{~\beta} (\jac^{-1})^\beta_{~\mu}}\,.
\end{eqnarray}


\phantomsection
\addcontentsline{toc}{section}{References}

\bibliographystyle{JHEP}
\bibliography{review,newrefs,newrefs_lucas}

\end{document}